%% file: main.tex
\documentclass[11pt,letterpaper]{article}
\input{preamble.tex}
\title{Advancing Revenue Certificates for Auction Design}
\author{Yunxuan Ma\thanks{I used Astra 6.3 to help design the method and to draft and revise this paper. Generative AI also assisted with mathematical derivations, implementation, numerical analysis, and literature review. Throughout the
study, I guided the research via extensive instructions and reviewed all results. I take full responsibility for any remaining errors.}}
\date{December 29, 2026}
\begin{document}
\maketitle
\begin{abstract}
\input{Contents/Components/0_Abstract.tex}
\end{abstract}
\input{Contents/body.tex}

\end{document}

%% file: preamble.tex
\usepackage[T1]{fontenc}
\usepackage{lmodern,microtype}
\usepackage[margin=1in]{geometry}
\usepackage{amsmath,amssymb,amsthm,mathtools,bm}
\usepackage{graphicx,booktabs,multirow,adjustbox,caption}
\usepackage{xcolor,tikz}
\usetikzlibrary{arrows.meta,calc}
\usepackage[round,authoryear]{natbib}
\usepackage{url}
\usepackage[hidelinks,pdfauthor={Yunxuan Ma},pdftitle={Advancing Revenue Certificates for Auction Design}]{hyperref}
\usepackage[capitalize,noabbrev]{cleveref}
\allowdisplaybreaks[1]
\newtheorem{theorem}{Theorem}[section]
\newtheorem{lemma}[theorem]{Lemma}
\newtheorem{proposition}[theorem]{Proposition}
\crefname{appendix}{Appendix}{Appendices}
\Crefname{appendix}{Appendix}{Appendices}
\newcommand{\bbE}{\mathbb{E}}
\newcommand{\bbR}{\mathbb{R}}
\newcommand{\calV}{\mathcal{V}}
\newcommand{\calT}{\mathcal{T}}
\newcommand{\one}{\bm{1}}
\newcommand{\dd}{\mathrm{d}}
\newcommand{\OPT}{\mathrm{OPT}}
\newcommand{\Rev}{\mathrm{Rev}}

%% file: Contents/Components/0_Abstract.tex
\begingroup
A learned auction's revenue alone cannot tell a seller how much more any truthful auction could earn. We derive upper bounds on optimal Bayesian incentive-compatible revenue for independent, identically distributed additive buyers. Each buyer's item values may have an arbitrary joint law on the unit cube. We price the supply of each item and split buyer utility across items. Along each coordinate, incentive compatibility then reduces the calculation to maximizing over one-dimensional thresholds. A finite optimization problem selects the prices and utility shares. A separate calculation bounds all thresholds under the original law, including those missed by the optimization grid. On 32 multi-buyer, multi-item benchmarks with up to 10 buyers and 10 items, the average gap above the DSIC revenue estimates falls from $28.63\%$ using expected social surplus to $3.52\%$ using our bounds. On the ten-buyer, ten-item uniform benchmark, the certified upper bound is $8.470785$ and computation takes $10.18$ seconds. We also derive confidence bounds from samples when all item values are i.i.d.
\endgroup

%% file: Contents/body.tex
\input{Contents/Components/1_Introduction.tex}
\input{Contents/Components/2_Preliminary.tex}
\input{Contents/Components/3_Methodology.tex}
\input{Contents/Components/4_Experiments.tex}
\input{Contents/Components/5_Conclusion.tex}
\clearpage
\bibliographystyle{plainnat}
\bibliography{reference}
\clearpage
\appendix
\input{Contents/Components/A_RelatedWorks.tex}
\input{Contents/Components/B_OmittedProofs.tex}
\input{Contents/Components/C_OmittedExperimentalDetails.tex}
\input{Contents/Components/D_ImplementationDetails.tex}
\input{Contents/Components/E_FiniteSampleGuarantees.tex}

%% file: Contents/Components/1_Introduction.tex
\section{Introduction}
\label{sec:introduction}

Designing incentive-compatible auctions that maximize expected revenue is a fundamental problem at the intersection of game theory and computer science, with applications in the multibillion-dollar online advertising industry.\footnote{Google reported \$82 billion in advertising revenue in Q3 2026 \citep{alphabet2026q3}.}
When there is a single item, \citet{myerson1981optimal} characterizes the optimal auction in closed form. For multi-item settings, closed-form optimal auctions are known only in special cases, mostly with a single buyer \citep{manelli2006bundling,pavlov2011optimal,daskalakis2017strong,yao2017dominant,giannakopoulos2018duality}.
Recently, research in automated mechanism design \citep{sandholm2003automated,sandholm2015automated,shen2019automated} and differentiable economics \citep{curry2023differentiable,dutting2024optimal,wang2024gemnet} has led to algorithms that learn high-revenue, incentive-compatible auctions when the optimum is unknown.

However, the learned auctions may still be far from optimal.
On a benchmark with 3 additive buyers, 10 items, and i.i.d.\ uniform values on $[0,1]$, a sequence of works \citep{curry2023differentiable,duan2023scalable,duan2026objective,ma2027learning} report that their incentive-compatible auctions earn up to $8.9\%$ more revenue than the incentive-compatible auctions learned by prior works.
Sellers would like to know whether revenues of existing auctions can be further improved.
This motivates a natural question:

\begin{center}
\emph{How large is the revenue gap between\\*
learned auctions and the optimal auction?}
\end{center}

Without a clear answer to this question, it's unclear how much room remains for improving existing incentive-compatible auctions and auction learning algorithms.
Since computing the exact optimal revenue appears intractable for general multi-buyer, multi-item settings, a practical alternative is to compute an upper bound on it.

Compared with the extensive work on learning high-revenue auctions, computing revenue upper bounds for multi-buyer, multi-item auctions has received much less attention.
To our knowledge, the works closest to ours are \citet{jiang2026duality} and \citet{atashbar2026bayesian}.
\citet{jiang2026duality} combine duality with deep learning to certify upper bounds on the revenue of dominant-strategy incentive-compatible (DSIC) auctions up to 3 buyers and 2 items.
\citet{atashbar2026bayesian} brackets the optimal revenue of Bayesian incentive-compatible (BIC) auctions within {$[0.8936, 0.8940]$} for 2 buyers and 2 items with uniform value distributions.
However, computing tighter revenue upper bounds for larger number of buyers and items with general valuation distribution remains open.

\subsection{Our Contributions}
We propose a new method that computes upper bounds on the optimal revenue of BIC auctions up to 10 buyers and 10 items.
Our key idea is to formulate an infinite-constraint linear program (LP) such that every BIC auction corresponds to a feasible solution of the LP where the objective equals the auction
revenue. We further solve the finite-constraint LP that approximates the infinite one and bound the gap between infinite- and finite-constraint LPs.
Therefore, the summation of finite LP's optimal value and the proved bound is no less than the optimal revenue of BIC auctions.
Since every DSIC auction is also BIC, our bounds apply to DSIC auctions as well.

On the multi-buyer, multi-item settings studied in \citet{jiang2026duality},
our bounds reduce the revenue gap by 37.74\% on average, and is $1000\times$ faster than theirs.
Moreover, across all our multi-buyer, multi-item settings with diverse valuation distributions, our method gives an average revenue gap of 3.52\% over the best-available DSIC auctions, compared with 28.63\% when a naive baseline--social surplus--serves as the upper bound.

\subsection{Further Related Works}
For two additive buyers and two items with i.i.d.\ uniform values on $[0,1]$, \citet{atashbar2026dsic} characterizes optimal DSIC revenue as the limit of a decreasing sequence of LP upper bounds.
A feasible auction and a separate dual certificate place this revenue between $[0.87697, 0.87792]$.
\citet{sun2026randomizedmenumechanismtwobidder} improves this lower bound to $0.87734$ by constructing a DSIC auction in which each buyer's menu of lotteries depends on the other buyer's report.
Under the same i.i.d.\ uniform assumption, \citet{yin2026optimalmultiitemauctionscost} analyzes the form of the optimal BIC auction and proves that imposing DSIC strictly reduces optimal revenue whenever there are at least two buyers and at least two items.

For more general settings, \citet{atashbar2026general} gives a limiting construction of optimal DSIC auctions and finite-stage revenue bounds for any finite numbers of buyers and items when the joint density is positive almost everywhere on a box. The construction allows dependence across buyers.
\citet{kolesnikov2022beckmann} formulate BIC revenue maximization as an optimal transport problem and prove that discretized LPs converge to the optimum as the grid is refined. They compute the optimal BIC auctions in 2 items, uniform value distribution settings on discretized grids.
Computing tighter revenue upper bounds for larger number of buyers
and items with general valuation distribution remains open.\footnote{\interlinepenalty=10000 A more complete discussion of related works is provided in \cref{app:related}.}

%% file: Contents/Components/2_Preliminary.tex
\begingroup
\section{Preliminary}
\label{sec:setup}

\subsection{Model}
\label{sec:model}

A seller holds one indivisible unit of each of $m$ items and faces $n$ buyers. Write $[m]=\{1,\ldots,m\}$ and $[n]=\{1,\ldots,n\}$. Each buyer $i\in[n]$ privately observes a valuation vector $v_i=(v_{i1},\ldots,v_{im})\in\calV=[0,1]^m$ and values any bundle $S\subseteq[m]$ additively at $v_i(S)=\sum_{j\in S}v_{ij}$. Buyers' valuation vectors are drawn independently from a common probability distribution $F$ on $\calV$, where a buyer's values across items may be correlated. Write $V\sim F$ for a generic buyer's type and $v=(v_1,\ldots,v_n)$ for a valuation profile.

By the revelation principle, we restrict attention to direct mechanisms $(a,p)$, where $a_{ij}(v)\in[0,1]$ is the probability that buyer $i$ receives item $j$ and $p_i(v)\in\bbR$ is buyer $i$'s expected payment at report profile $v$. Ex-post feasibility requires $\sum_{i=1}^n a_{ij}(v)\le 1$ for every item $j\in[m]$ and profile $v\in\calV^n$, which allows items to be withheld. We use $s_+=\max\{s,0\}$ and write $\one\{E\}$ for the indicator of event $E$. Buyers are risk neutral with quasilinear utility $t\cdot a_i(v)-p_i(v)$ when their true type is $t$. All mechanism rules are measurable and all expectations are finite.

\paragraph{DSIC, BIC, and interim representation.}
A mechanism is dominant-strategy incentive-compatible (DSIC) if for every buyer $i\in[n]$, true type $t\in\calV$, misreport $t'\in\calV$, and opposing profile $v_{-i}\in\calV^{n-1}$,
\begin{equation}
t\cdot a_i(t,v_{-i})-p_i(t,v_{-i})\ \ge\ t\cdot a_i(t',v_{-i})-p_i(t',v_{-i}).
\label{eq:dsic}
\end{equation}
Ex-post individual rationality (IR) requires the left side of \eqref{eq:dsic} to be nonnegative for all $i,t,v_{-i}$.

When opponents report truthfully, buyer $i$'s interim allocation rule is $x_i(t)=\bbE_{v_{-i}}[a_i(t,v_{-i})]$ and her truthful interim utility is $u_i(t)=t\cdot x_i(t)-\bbE_{v_{-i}}[p_i(t,v_{-i})]$. A mechanism is Bayesian incentive-compatible (BIC) if for all $i\in[n]$ and $t,t'\in\calV$,
\begin{equation}
u_i(t)\ \ge\ u_i(t')+(t-t')\cdot x_i(t'),
\label{eq:bic}
\end{equation}
and interim IR if $u_i(t)\ge 0$ for all $i$ and $t$. In \eqref{eq:bic}, reporting $t'$ yields the interim allocation and expected payment of $t'$, changing buyer $i$'s value by $(t-t')\cdot x_i(t')$. Expressing expected payment as allocated value minus utility gives expected revenue
\begin{equation}
\Rev(a,p)\ =\ \sum_{i=1}^n \bbE\big[V\cdot x_i(V)-u_i(V)\big].
\label{eq:rev}
\end{equation}
Let $\OPT^{\mathrm{BIC}}(n,m,F)$ denote the supremum of \eqref{eq:rev} over feasible BIC, interim-IR mechanisms, and define $\OPT^{\mathrm{DSIC}}(n,m,F)$ analogously for DSIC, ex-post IR mechanisms.

\input{Contents/Statements/lem_dsic-implies-bic.tex}

\input{Contents/Floats/fig_revenue-hierarchy.tex}

Proofs for \cref{sec:setup,sec:method} appear in \cref{app:proofs}. We abbreviate $\OPT^{\mathrm{BIC}}(n,m,F)$ as $\OPT$ when clear from context.

Our primary goal is to compute tight, provable upper bounds on $\OPT^{\mathrm{BIC}}(n,m,F)$. As illustrated in \cref{fig:revenue-hierarchy}, we compute a certified upper bound on $\OPT^{\mathrm{BIC}}$ (the rightmost point on the revenue axis), which by \cref{lem:dsic-implies-bic} also upper-bounds $\OPT^{\mathrm{DSIC}}$ and bounds the gain over a DSIC auction of known expected revenue.

\subsection{Border Feasibility}
\label{sec:border-feasibility}

Because buyers are i.i.d., uniformly permuting buyer identities before applying a mechanism preserves revenue, feasibility, BIC, and interim IR. Hence we may assume without loss of generality a common interim pair $(x,u)$ across all buyers. By \eqref{eq:bic} with $t'=0$, every type earns at least $u(0)\ge 0$. Adding $u(0)$ to every payment preserves BIC and interim IR while raising revenue by $n u(0)$, so we may restrict the revenue supremum to rules with $u(0)=0$. Applying \eqref{eq:bic} at $t=0$ against $t'$ then gives $u(t')\le t'\cdot x(t')$, yielding
\begin{equation}
0\ \le\ u(t)\ \le\ t\cdot x(t)\ \le\ m\qquad\forall\,t\in\calV.
\label{eq:normal}
\end{equation}
Moreover, \eqref{eq:bic} expresses $u$ as a pointwise supremum of affine functions, so $u$ is convex and $x(t)$ is a subgradient of $u$ at $t$ \citep{rochet1987necessary}.

For any item $j\in[m]$ and measurable set $A\subseteq\calV$, a buyer in $A$ can receive item $j$ only if at least one of the $n$ i.i.d.\ buyers has a type in $A$. This yields Border's feasibility condition \citep{border1991implementation}:
\begin{equation}
n\,\bbE\big[x_j(V)\one\{V\in A\}\big]\ \le\ 1-\big(1-\Pr(V\in A)\big)^n.
\label{eq:border}
\end{equation}

\input{Contents/Statements/prop_border-characterization.tex}

Therefore, the optimal BIC revenue admits the reduced-form program
\begin{equation}
\begin{split}
\OPT^{\mathrm{BIC}}(n,m,F)\ =\ \sup_{x,u}\quad &n\,\bbE\big[V\cdot x(V)-u(V)\big]\\
\text{subject to}\quad &\eqref{eq:bic},\ \eqref{eq:border},\ u\ge 0,\ 0\le x\le 1.
\end{split}
\label{eq:reduced-opt}
\end{equation}
\endgroup

%% file: Contents/Statements/lem_dsic-implies-bic.tex
\begingroup
\begin{lemma}[DSIC implies BIC]
\label{lem:dsic-implies-bic}
Every feasible DSIC, ex-post IR mechanism is also BIC and interim IR. Consequently, $\OPT^{\mathrm{DSIC}}(n,m,F)\le\OPT^{\mathrm{BIC}}(n,m,F)$.
\end{lemma}
\endgroup

%% file: Contents/Floats/fig_revenue-hierarchy.tex
\begingroup
\begin{figure}[htbp]
\centering
\begin{tikzpicture}[x=1cm, y=1cm, >=stealth]
  \draw[thick, ->] (0,0) -- (6.95,0) node[right, font=\scriptsize] {Revenue};

  \fill (0.80,0) circle (2.2pt);
  \node[below, align=center, font=\scriptsize, yshift=-3pt] at (0.80,0) {Known DSIC\\[-1pt]revenue};

  \fill (2.55,0) circle (2.2pt);
  \node[below, align=center, font=\scriptsize, yshift=-3pt] at (2.55,0) {$\OPT^{\mathrm{DSIC}}$};

  \fill (4.20,0) circle (2.2pt);
  \node[below, align=center, font=\scriptsize, yshift=-3pt] at (4.20,0) {$\OPT^{\mathrm{BIC}}$};

  \draw[thick] (5.85,0) circle (4.2pt);
  \fill (5.85,0) circle (2.2pt);
  \node[below, align=center, font=\scriptsize\bfseries, yshift=-4pt] at (5.85,0) {BIC upper\\[-1pt]bound};

  \node[draw, rounded corners=2pt, thick, align=center, font=\scriptsize\bfseries, inner sep=2.5pt] (target) at (5.85,0.90) {Computed by\\[-1pt]our method};
  \draw[thick, ->] (target.south) -- (5.85,0.18);
\end{tikzpicture}%

\caption{Revenue ordering for any auction setting $(n,m,F)$. From left to right: the revenue of a known DSIC auction, the optimal DSIC revenue $\OPT^{\mathrm{DSIC}}$, the optimal BIC revenue $\OPT^{\mathrm{BIC}}$ (\cref{lem:dsic-implies-bic}), and a certified BIC revenue upper bound. Our method computes the rightmost quantity, which upper-bounds both $\OPT^{\mathrm{BIC}}$ and $\OPT^{\mathrm{DSIC}}$ and bounds the remaining revenue gap above known DSIC auctions.}
\label{fig:revenue-hierarchy}
\end{figure}
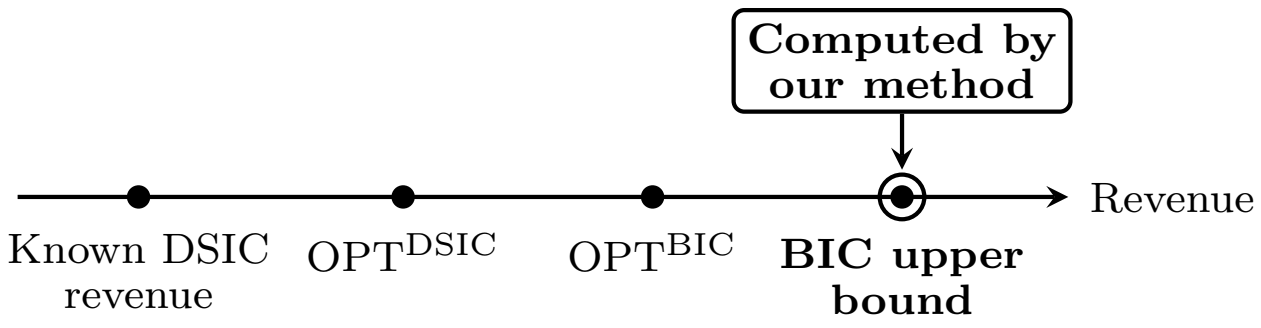
\endgroup

%% file: Contents/Statements/prop_border-characterization.tex
\begingroup
\begin{proposition}[Symmetric Border characterization]
\label{prop:border-characterization}
A measurable interim allocation rule $x:\calV\to[0,1]^m$ is implementable by an ex-post feasible, bidder-symmetric mechanism if and only if \eqref{eq:border} holds for every item $j\in[m]$ and every measurable set $A\subseteq\calV$.
\end{proposition}
\endgroup

%% file: Contents/Components/3_Methodology.tex
\begingroup
\section{Methodology}
\label{sec:method}

We bound \eqref{eq:reduced-opt} by assigning a price to each layer of allocation probability. The prices are nonnegative multipliers on supply constraints. They let us bound one buyer's expected payment without knowing the allocation rule. We first prove this bound for any joint item law. We then fit its parameters with a finite LP and evaluate them over all thresholds, including those omitted by the LP.

\subsection{Price-Envelope Relaxation for General Distributions}
\label{sec:general-dual}

\paragraph{Pricing supply.}
Fix an item $j$. Apply \eqref{eq:border} to $A=\{v:x_j(v)>t\}$ and subtract $t\Pr(V\in A)$ per buyer. Maximizing over the mass of $A$ bounds $\bbE[(x_j(V)-t)_+]$ by $G_n(t)$ below. For example, with two buyers and $t=1/2$, the bound is $\max_{0\le z\le1}(z-z^2)/2=1/8$. Choose $0=t_0<\cdots<t_H=1$. Throughout, $h=0,\ldots,H-1$ indexes $(t_h,t_{h+1}]$, with width $\Delta_h=t_{h+1}-t_h$. Set $\lambda_{j,-1}=0$ and charge $\lambda_j(q)=\lambda_{j,h}$ on tier $h$.

\input{Contents/Statements/prop_border-price.tex}

For $q=0$ take $\lambda_j(0)=0$. Write $C_j(\lambda_j)$ for the first sum in \eqref{eq:border-price}. This supply cost pays for the prices deducted in the integral, regardless of the dependence between items.

\paragraph{Splitting utility.}
Let $F_{-j}$ be the law of $V_{-j}$ and $K_{j,z}$ a regular conditional law of $V_j$ given $V_{-j}=z$. Write $(s,z)$ for the type with coordinate $j$ equal to $s$ and remaining coordinates $z$. Choose integrable shares $\alpha_j$ summing to one $F$-almost surely. Then
\begin{equation}
\begin{aligned}
&\bbE\Big[\sum_{j=1}^m V_j x_j(V)-u(V)\Big]\\
&\qquad=\sum_{j=1}^m\bbE\big[V_j x_j(V)-\alpha_j(V)u(V)\big].
\end{aligned}
\label{eq:utility-split}
\end{equation}
We allow signed shares. Define their conditional means
\[
c_j(z)=\bbE_{S\sim K_{j,z}}[\alpha_j(S,z)].
\]
Taking $\alpha_j=1/m$ always gives $c_j\ge0$. More generally, $\alpha_j$ can exceed one or be negative on part of a line. This freedom allows the bound to charge utility where it most reduces a threshold payoff. Only the conditional mean must be nonnegative in the first bound below.

\paragraph{Eliminating the allocation rule.}
Along each coordinate, BIC orders the types receiving any given layer $q$ of allocation. The choice at a threshold matters when the conditional law has an atom.

\input{Contents/Statements/prop_general-threshold.tex}

For a fixed $z$, the threshold at layer $q$ splits reports according to whether allocation exceeds $q$. Substituting \eqref{eq:threshold-u} leaves a boundary term $-u(0,z)c_j(z)$. It is nonpositive if $c_j(z)\ge0$. In the remaining integral, each layer contributes at most the payoff of its best threshold. Different layers may choose thresholds independently, even when those choices cannot arise from a single mechanism.

\input{Contents/Statements/thm_general-price-bound.tex}

\subsection{Dual-Resolution Grid, Finite LP, and Continuous Certification}
\label{sec:grid-cert}

\paragraph{Coarse cells and fine thresholds.}
Partition each coordinate into $L$ disjoint intervals $I_{j,i}$, assigning every endpoint to one interval. Each cell $C_{\mathbf s}=\prod_j I_{j,s_j}$ has mass $w_{\mathbf s}$. Here $a_{\mathbf s,j}$ denotes a utility weight indexed by a cell, distinct from the allocation rule $a_{ij}(v)$. Use constant shares $\alpha_{\mathbf s,j}=a_{\mathbf s,j}/w_{\mathbf s}$ there, setting both quantities to zero on null cells. Write $(i,r)$ for a cell index with coordinate $j$ equal to $i$ and remaining indices $r$. Retain transverse cells $C_{-j,r}$ with $w_{jr}=\Pr(V_{-j}\in C_{-j,r})>0$. Write $\bbE_{jr}$ for expectation conditional on this event.

\input{Contents/Floats/fig_grid-variables.tex}

\paragraph{Finite price-envelope LP.}
Choose a finite set $\calT_j$ of threshold pairs $\tau=(\theta,\diamond)$, using $Q$ subdivisions per coarse interval, both endpoint choices at atoms, and the empty tail $(1,>)$. At a fixed $\tau$, the cell average $f_{jrh}(\tau)=\bbE_{jr}[g_{jh}(V_{-j},\tau)]$ is affine in $(\lambda,a)$ by \eqref{eq:general-phi}. In particular, writing $C_i=C_{(i,r)}$ and omitting null cells gives
\[
\begin{aligned}
w_{jr}f_{jrh}(\tau)
={}&w_{jr}\bbE_{jr}[(V_j-\lambda_{j,h})\one\{V_j\diamond\theta\}]\\
&-\sum_i a_{(i,r),j}\bbE[(V_j-\theta)_+\mid V\in C_i].
\end{aligned}
\]
This follows by conditioning the utility term on $C_i$ and canceling its mass. The first term needs the tail mass and tail first moment with the specified endpoint convention. The second uses a strict tail since the excess vanishes at equality. These quantities determine the rows even for dependent items. We minimize the following per-buyer objective. The weights and envelope variables are real, with null cells omitted. The convention $\lambda_{j,-1}=0$ enforces nonnegativity at $h=0$.
\begin{equation}
\begin{aligned}
\min_{\lambda,a,y}\quad
 &\sum_j C_j(\lambda_j)+\sum_{j,r,h}w_{jr}\Delta_h y_{jrh}\\
\text{s.t.}\quad
 &y_{jrh}\ge f_{jrh}(\tau) &&\forall j,r,h,\ \tau\in\calT_j,\\
 &\sum_j a_{\mathbf s,j}=w_{\mathbf s} &&\forall\mathbf s,\\
 &\sum_i a_{(i,r),j}\ge0 &&\forall j,r,\\
 &\lambda_{j,h}\ge\lambda_{j,h-1} &&\forall j,h .
\end{aligned}
\label{eq:finite-price-lp}
\end{equation}
On a full grid there are $mL^m$ share variables, $mH$ prices and $mHL^{m-1}$ envelope variables. The $O(mHL^m Q)$ envelope rows each involve at most $L$ shares, one price and one envelope variable. Increasing $Q$ changes the rows, leaving the variables fixed.

\paragraph{What the LP can miss.}
For any feasible prices and shares, a common threshold in a transverse cell need not maximize each conditional payoff. Even with independent items, the finite set of thresholds may miss a maximum within one interval.

Consequently, even an exact LP optimum can be too small. With two uniform buyers and one item, take $L=2$ equal intervals, $Q=1$, $t_1=1/2$, $H=2$, prices $(0,1/2)$ and knots $0,1/2,1$. The tier payoff $(\theta-\lambda_{1,h})(1-\theta)$ gives $y=(1/4,0)$ and a feasible total objective $3/8$. A second-price auction with reserve $1/2$ earns $5/12$. The missing second-tier peak at $3/4$ raises the bound for these prices to $7/16$ (\cref{app:proofs}).

\paragraph{Continuous certification.}
Keep the shares, replace each price by the running maximum of zero and all prices through its tier, and recompute the supply cost. Discard $y$. For correlated items, even a continuum of common thresholds can underestimate the required envelope since
\[
\sup_{\tau}\bbE_{jr}[g_{jh}(V_{-j},\tau)]
\le\bbE_{jr}[\Phi_{jh}(V_{-j})].
\]
Likewise, a nonnegative cell average of $c_j$ can hide lines with $c_j(z)<0$. Both issues arise for fitted parameters from either an LP or a projected search.

The utility terms require two one-sided corrections. We use hats for the candidate parameters and associated quantities. The price $\widehat\lambda_{j,h}$ is always the repaired value $\max(0,\lambda_{j,0},\ldots,\lambda_{j,h})$ and $\widehat\alpha_{\mathbf s,j}=\widehat a_{\mathbf s,j}/w_{\mathbf s}$ on positive-mass cells. Replacing the utility charge by the fitted shares leaves a difference of $(\sum_j\widehat\alpha_j-1)u$. Only a positive difference needs compensation. On each line the remaining boundary term is $-\widehat c_j(z)u(0,z)$. Only a negative conditional share can make this positive. In both cases \eqref{eq:normal} bounds the utility by $m$.

One can bound the error between knots even for a law with atoms. Fix a line $z$ and let $D$ be the largest gap in a verification grid containing $0,1$ and both endpoint choices at each knot. Suppress hats and let $\Phi^{\rm grid}_{jh}(z)$ be the largest payoff on this grid. Then
\[
\begin{aligned}
0&\le\Phi_{jh}(z)-\Phi^{\rm grid}_{jh}(z)\\
 &\le D\big(1+\bbE_{S\sim K_{j,z}}|\alpha_j(S,z)|\big).
\end{aligned}
\]
Indeed, for a threshold in $[a,b]$ between adjacent knots, compare it with the closed tail at $a$ if $\lambda_{j,h}\le a$, and with the open tail at $b$ if $\lambda_{j,h}\ge b$. In either case the comparison only adds nonnegative or removes nonpositive priced values. If the price lies inside $[a,b]$, either comparison loses at most $D$ since only values in that interval can switch and $|S-\lambda_{j,h}|\le D$ there. The excess $(S-\theta)_+$ changes by at most $D$ in all cases. Integrating and taking the supremum proves the claim. This bound compares maxima on the same line. One must still average the line maxima in the correct order.

\input{Contents/Statements/thm_continuous-certification.tex}

We report an outward upper enclosure $U$ of $n$ times the right side of \eqref{eq:cert-upper}. The LP tolerance affects the candidate, and no optimality guarantee from the solver is needed. For example, if $F$ has finite support, group the points by their exact other coordinates $z$. Within a group, compare the open and closed tails at each distinct value of $V_j$ and at $0,1$. The payoff is affine between successive values. These comparisons give the exact supremum for that group and the same conditional probabilities determine $\widehat c_j(z)$. Average the resulting maxima and negative parts using the group masses. This procedure needs exact conditional information only at the finitely many transverse points of positive probability.

For a continuous law, partition the transverse space and bound the line supremum and negative part on each piece before integrating. The verification partition can differ from the fitting grid. A conservative alternative for the boundary term alone follows from conditional Jensen,
\[
 \eta_{jr}\le\sum_i(-\widehat a_{(i,r),j})_+ .
\]
A tight numerical bound still requires control of the conditional envelopes. The coarse cell masses alone generally do not determine them.

\paragraph{How to evaluate a certificate.}
Given a candidate, first repair its prices. Compute the supply costs and the cell residuals $\delta_{\mathbf s}$. For each item, transverse cell and price tier, bound the conditional maximum before averaging, and compute an upper bound on $\eta_{jr}$ once per transverse cell. Sum these terms as in \eqref{eq:cert-upper} and multiply by $n$. Any valid upper enclosures suffice, so one may compare several certified candidates and keep the smallest bound. The next example shows why the correction for $\eta_{jr}$ is essential.

\paragraph{A missed boundary term.}
Consider one buyer and two items with three equally likely types
\[
 A=(0,1/2),\quad B=(0,3/4),\quad D=(1/16,1/2).
\]
Cut both axes at $1/32$. Set $\alpha_1=-1/2$ on the cell containing $A,B$ and $\alpha_1=1$ on the cell containing $D$. Take $\alpha_2=1-\alpha_1$ and one tier priced at zero. All coarse share constraints hold. Yet $c_1(1/2)=1/4$ and $c_1(3/4)=-1/2$. Averaging before taking the negative part would give zero.

For item one the line suprema at $V_2=1/2,3/4$ are $1/32,0$. For item two those at $V_1=0,1/16$ are $7/16,1/2$. On each line it suffices to check the support points with both endpoint choices, since the payoff between points is affine. Thus even with exact line suprema, omitting the correction gives
\[
 \tfrac23(\tfrac1{32}+\tfrac7{16})+\tfrac13(0+\tfrac12)
 =\tfrac{23}{48}<\tfrac12.
\]
Selling item two alone at price $1/2$ with acceptance at equality earns $1/2$. The boundary term on the line through $B$ contributes $(1/3)(1/4)(1/2)=1/24$ for this auction. Equation~\eqref{eq:cert-upper} safely allows $2(1/3)(1/2)=1/3$ for all auctions, giving $13/16$.

\subsection{Exploiting Independence and Symmetry}
\label{sec:special-structures}

\paragraph{Independent items.}
If $F=\bigotimes_j F_j$, then $K_{j,z}=F_j$ almost surely. On each transverse cell both the share profile and this law are fixed. Thus $\eta_{jr}=(-\sum_i\widehat a_{(i,r),j})_+$ and the envelope is constant there. Suppressing hats and writing $S\sim F_j$ and $\tau=(\theta,\diamond)$, we obtain
\begin{equation}
\begin{aligned}
w_{jr}\Phi_{jh}(z)&=\sup_{\tau\in\calT}\Big\{
 w_{jr}\bbE[(S-\lambda_{j,h})\one\{S\diamond\theta\}]\\
 &-\sum_i a_{(i,r),j}
 \bbE[(S-\theta)_+\mid S\in I_{j,i}]\Big\}.
\end{aligned}
\label{eq:product-phi}
\end{equation}
We omit zero-mass intervals. Marginal probabilities and first partial moments determine every term, with one-sided limits at atoms. Each item may have its own distribution and prices.

\paragraph{Item symmetry.}
If the law is invariant under item permutations, even correlated items admit a common price schedule and shared parameters for cells related by permutations.

\input{Contents/Statements/prop_item-symmetry.tex}
\input{Contents/Statements/thm_orbit-reduction.tex}

For $m=10$ and $L=6$, the $6^{10}=60{,}466{,}176$ cells reduce to at most $3{,}003$ representatives and $2{,}002$ transverse representatives. For i.i.d.\ items we combine this reduction with \eqref{eq:product-phi}. \Cref{app:implementation} details the verification procedures.
\endgroup

%% file: Contents/Statements/prop_border-price.tex
\begingroup
\begin{proposition}[Border shadow-price relaxation]
\label{prop:border-price}
For any joint valuation distribution $F$ on $[0,1]^m$, any feasible bidder-symmetric interim allocation rule $x:\calV\to[0,1]^m$, any item $j\in[m]$, thresholds $0=t_0<t_1<\cdots<t_H=1$, and nondecreasing nonnegative prices $0=\lambda_{j,-1}\le\lambda_{j,0}\le\cdots\le\lambda_{j,H-1}$,
\begin{equation}
\begin{aligned}
\bbE\big[V_j x_j(V)\big]\le{}
&\sum_{h=0}^{H-1}(\lambda_{j,h}-\lambda_{j,h-1})G_n(t_h)\\
&+\bbE\Big[\int_0^{x_j(V)}\big(V_j-\lambda_j(q)\big)\,\dd q\Big],
\end{aligned}
\label{eq:border-price}
\end{equation}
where $\lambda_j(q)=\lambda_{j,h}$ on $(t_h,t_{h+1}]$ and $G_n(t)=\max_{z\in[0,1]}\{\frac{1-(1-z)^n}{n}-tz\}$ equals $\frac{1}{n}-t+\frac{n-1}{n}t^{\frac{n}{n-1}}$ for $n\ge 2$ and $1-t$ for $n=1$.
\end{proposition}
\endgroup

%% file: Contents/Statements/prop_general-threshold.tex
\begingroup
\begin{proposition}[Coordinatewise thresholds]
\label{prop:general-threshold}
For a normalized BIC rule on $\calV$, $u$ is convex and $1$-Lipschitz in $\ell_1$. Fix $j,z$ and $q\in(0,1]$. The set $D_j(q,z)=\{s:x_j(s,z)>q\}$ is an upper interval with threshold $\theta_j(q,z)=\inf D_j(q,z)$, taking $\inf\varnothing=1$. For all $s\in[0,1]$,
\begin{equation}
\begin{aligned}
x_j(s,z)&=\int_0^1\one\{s\in D_j(q,z)\}\,\dd q,\\
u(s,z)&=u(0,z)+\int_0^1(s-\theta_j(q,z))_+\,\dd q.
\end{aligned}
\label{eq:threshold-u}
\end{equation}
\end{proposition}
\endgroup

%% file: Contents/Statements/thm_general-price-bound.tex
\begingroup
\begin{theorem}[Price bound for a joint item law]
\label{thm:general-price-bound}
Fix nonnegative nondecreasing prices as in \cref{prop:border-price} and integrable shares summing to one almost surely. Assume $c_j(z)\ge0$ for $F_{-j}$-almost every $z$ for each $j$. For $\tau=(\theta,\diamond)$ in $\calT=[0,1]\times\{>,\ge\}$, define
\begin{equation}
\begin{aligned}
g_{jh}(z,\tau)&=\bbE_{S\sim K_{j,z}}\big[
 (S-\lambda_{j,h})\one\{S\diamond\theta\}\\
 &\hspace{54pt}-\alpha_j(S,z)(S-\theta)_+\big],\\
\Phi_{jh}(z)&=\sup_{\tau\in\calT}g_{jh}(z,\tau).
\end{aligned}
\label{eq:general-phi}
\end{equation}
Then for any joint item law $F$,
\begin{equation}
\frac{\OPT^{\mathrm{BIC}}}{n}\le
 \sum_j C_j(\lambda_j)+
 \sum_{j,h}\Delta_h\bbE_{Z\sim F_{-j}}[\Phi_{jh}(Z)] .
\label{eq:general-upper}
\end{equation}
\end{theorem}
\endgroup

%% file: Contents/Floats/fig_grid-variables.tex
\begingroup
\begin{figure}[htbp]
\centering
\begin{tikzpicture}[x=.93cm,y=.81cm,>=Stealth,font=\small]
\definecolor{linecdf}{RGB}{27,84,140}
\definecolor{tierfill}{RGB}{219,236,249}
\fill[tierfill] (0,1) rectangle (4,2);
\fill[blue!16] (2,1) rectangle (3,2);
\draw[step=1,gray!65,thin] (0,0) grid (4,3);
\draw[->] (0,0) -- (4.5,0) node[right] {$s$};
\draw[->] (0,0) -- (0,3.4) node[above] {$z$};
\draw[linecdf,thick] (0,1.36) -- (4,1.36);
\foreach \j in {0,...,16} \fill[linecdf] (\j/4,1.36) circle (1.45pt);
\node at (2.5,1.73) {$C_i$};
\node[below,align=center] at (2,-.27) {Coarse cells and threshold knots};
\begin{scope}[shift={(7,0)}]
\fill[tierfill] (0,1) rectangle (4,2);
\draw[gray!65] (0,1)--(4,1) (0,2)--(4,2) (0,3)--(4,3);
\draw[->] (0,0)--(4.5,0) node[right] {$s$};
\draw[->] (0,0)--(0,3.4) node[above] {$q$};
\foreach \y/\l in {0/0,1/t_1,2/t_2,3/1} \node[left] at (0,\y) {$\l$};
\draw[very thick,linecdf] (0,.25)--(.85,.25)--(.85,1.05)--(1.9,1.05)--(1.9,1.95)--(3,1.95)--(3,2.7)--(4,2.7);
\draw[dashed] (1.9,0)--(1.9,1.55);
\draw[->,thick] (1.9,1.55)--(4.2,1.55);
\node[below] at (1.9,0) {$\theta$};
\node[below,align=center] at (2,-.45) {Threshold at a fixed layer};
\end{scope}
\end{tikzpicture}
\caption{The two grids have different roles. This illustration shows two items, with value $s$ for one and $z$ for the other. Left, a transverse cell fixes the row of utility shares, and dots mark thresholds tested along one coordinate. Right, a monotone allocation curve crosses a layer in the shaded tier. The horizontal arrow shows the corresponding upper tail. Certification also covers thresholds between the dots.}
\label{fig:grid-variables}
\end{figure}
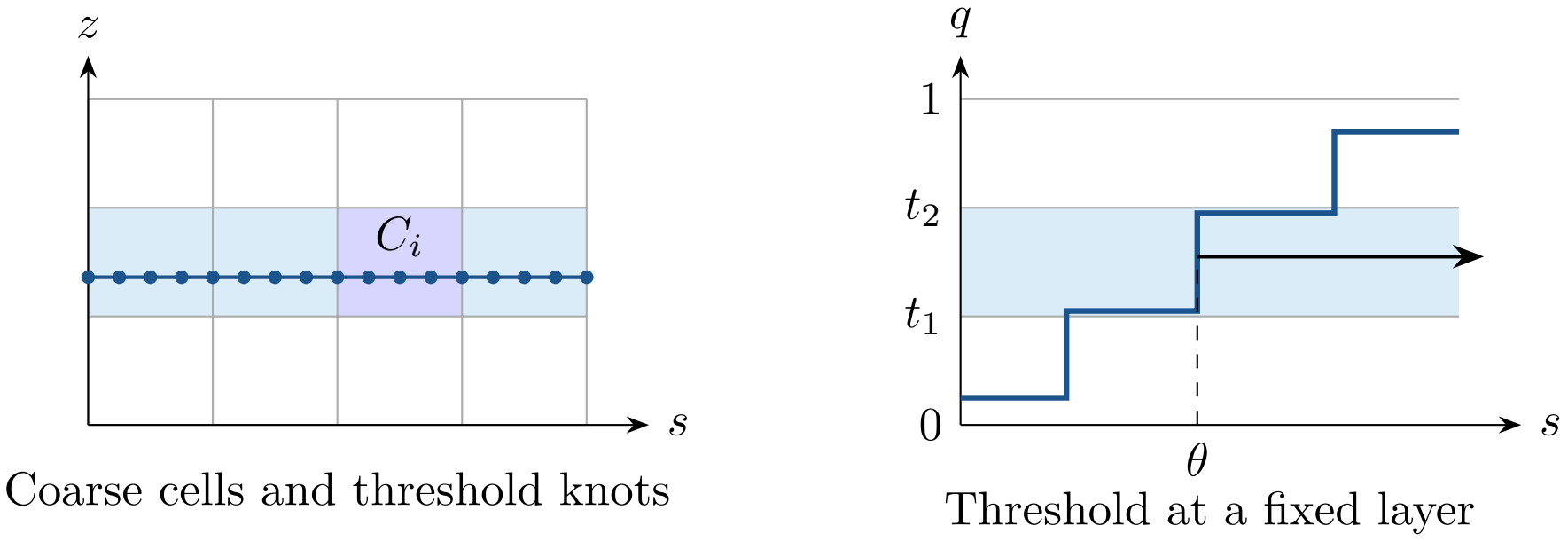
\endgroup

%% file: Contents/Statements/thm_continuous-certification.tex
\begingroup
\begin{theorem}[Continuous certification]
\label{thm:continuous-certification}
Take any finite cell weights $\widehat a$ vanishing on null cells and nonnegative nondecreasing prices $\widehat\lambda$. Evaluate $\widehat c_j$ and $\widehat\Phi_{jh}$ at these parameters. Suppose
$\overline\Phi_{jrh}\ge\bbE_{jr}[\widehat\Phi_{jh}(V_{-j})]$. Define
\[
\begin{aligned}
\delta_{\mathbf s}&=\Big(\sum_j\widehat a_{\mathbf s,j}-w_{\mathbf s}\Big)_+,\\
\eta_{jr}&=w_{jr}\bbE_{jr}\big[(-\widehat c_j(V_{-j}))_+\big].
\end{aligned}
\]
Then
\begin{equation}
\begin{aligned}
\frac{\OPT^{\mathrm{BIC}}}{n}\le{}&
 \sum_j C_j(\widehat\lambda_j)
 +\sum_{j,r,h}w_{jr}\Delta_h\overline\Phi_{jrh}\\
 &+m\sum_{\mathbf s}\delta_{\mathbf s}+m\sum_{j,r}\eta_{jr}.
\end{aligned}
\label{eq:cert-upper}
\end{equation}
\end{theorem}
\endgroup

%% file: Contents/Statements/prop_item-symmetry.tex
\begingroup
\begin{proposition}[Item symmetrization]
\label{prop:item-symmetry}
If $F$ is invariant under every permutation of the $m$ items, restricting to item-symmetric allocation and payment rules does not change $\OPT^{\mathrm{BIC}}(n,m,F)$.
\end{proposition}
\endgroup

%% file: Contents/Statements/thm_orbit-reduction.tex
\begingroup
\begin{theorem}[Orbit reduction for the price-envelope LP]
\label{thm:orbit-reduction}
Suppose $F$ is invariant under all item permutations $\pi\in S_m$ and the coarse and fine grids are identical across items. Restricting to a common price schedule $\lambda_0\le\cdots\le\lambda_{H-1}$ and $S_m$-invariant coarse utility weights $\alpha_{\pi\mathbf s,\pi(j)}=\alpha_{\mathbf s,j}$ preserves the optimal value of the finite price-envelope LP \eqref{eq:finite-price-lp}. The reduced LP has at most $\binom{L+m-1}{m}$ coarse orbit representatives and at most $\binom{L+m-2}{m-1}$ transverse line orbits.
\end{theorem}
\endgroup

%% file: Contents/Components/4_Experiments.tex
\begingroup
\section{Experiments}
\label{sec:experiments}

\subsection{Setup}
\label{sec:exp-setup}

We evaluate our price-envelope certification framework across 39 benchmark settings spanning i.i.d.\ items, asymmetric independent items, and correlated items, up to 10 buyers and 10 items. Subscripts $n,m$ denote the numbers of buyers and items. In \cref{tab:exp-known-optima,tab:exp-ec-comparison,tab:exp-iid-items}, item values are i.i.d.\ from $U[0,1]$ ($\mathrm{U}$), $\mathrm{Beta}(a,b)$ ($\mathrm{B}^{a,b}$), or the piecewise-uniform irregular mixture $\frac{3}{4}U[0,\frac{3}{8}]+\frac{1}{4}U[\frac{3}{8},1]$ ($\mathrm{I}$). In \cref{tab:exp-asymmetric-items}, $A^{a,b}_{n,m}$ draws item $j$ independently from $U[a,b+(j-1)(1-b)/(m-1)]$. In \cref{tab:exp-dependent-items}, $\mathrm{DS}_{n,m}$ is uniform on the simplex $\{v\in\bbR_+^m:\sum_j v_j\le 1\}$, and $\mathrm{DF}^\rho_{n,m}$ draws a common $U[0,1]$ value for all items with probability $\rho$ and independent $U[0,1]$ values with probability $1-\rho$.

We use COPT \citep{copt} (barrier method without crossover) for the LPs and projected L-BFGS for selected symmetric instances. We run both on an Apple M3 Pro with 36~GiB of unified memory. We verify our bounds using \cref{thm:continuous-certification} and the extensions in \cref{app:implementation}. We round the verified endpoints outward to multiples of $10^{-12}$. Main tables display nearest decimals. The outward-rounded upper bounds appear in \cref{tab:exp-runtime-metadata}. Across all 39 settings, end-to-end runtime (search plus continuous certification) has a median of $8.23$ seconds and a mean of $19.03$ seconds. The four multi-buyer instances in \cref{tab:exp-ec-comparison} take $0.88$--$1.96$ seconds each. Grid sizes $(L,Q,H)$ and per-setting timings appear in \cref{app:experiments}, and distribution-specific implementation details appear in \cref{app:implementation}.

\paragraph{Metrics and DSIC baselines.}
Let $x$ denote the reference revenue (a known optimum, its published approximation, or a DSIC revenue estimate), $y$ our certified upper bound, and $z$ the comparison bound. We report
\begin{equation}
\begin{aligned}
\mathrm{Gap}&=100\ln(y/x)\%,\\
\mathrm{Improve}&=100\left[1-\frac{\ln(y/x)}{\ln(z/x)}\right]\%.
\end{aligned}
\label{eq:metrics}
\end{equation}
We use $x=0.8773$ for $\mathrm{U}_{2,2}$ and the available precision elsewhere. We compute Improve only for $z>x$. We average percentages with equal weight per setting. A gap relative to a DSIC benchmark can reflect both learning error and a genuine difference between the BIC and DSIC optima. For learned DSIC baselines (AMA and VVCA, trained as detailed in \cref{app:experiments}), expected revenue is estimated via holdout Monte Carlo sampling. The \emph{Lower} column uses the DSIC lower bound of \citet{sun2026randomizedmenumechanismtwobidder} for $\mathrm{U}_{2,2}$ and the GemNet estimate of \citet{wang2024gemnet} for $\mathrm{B}^{1,2}_{2,2}$. The empirical references may have sampling error in either direction. None of these estimates enters the certificate.

\subsection{Experimental Results}
\label{sec:exp-results}

\paragraph{Sanity check on known optima.}
\Cref{tab:exp-known-optima} compares five known optima. The single-item revenues are $1/4$ and $17/32$ \citep{myerson1981optimal}. With one buyer and two items, the optimum is $(12+2\sqrt{2})/27$ \citep{manelli2006bundling,daskalakis2017strong}, giving a gap of $0.0048\%$. The Straight-Jacket Auction is optimal for any finite number of i.i.d.\ uniform items \citep{giannakopoulos2018duality,basford2026optimalitystraightjacketauction}. With the rounded five- and ten-item revenues, the gaps are $0.09\%$ and $0.19\%$, respectively.

\input{Contents/Floats/tab_exp-known-optima.tex}

\paragraph{Comparison with \citet{jiang2026duality}.}
\Cref{tab:exp-ec-comparison} compares our certified BIC bounds against the neural duality DSIC bounds of \citet{jiang2026duality} (EC 2026). On $\mathrm{U}_{1,2}$, our bound closes $99.05\%$ of the gap from $0.552$ to the exact optimum. Across the four multi-buyer, two-item settings ($\mathrm{U}_{2,2},\mathrm{U}_{3,2},\mathrm{B}^{1,2}_{2,2},\mathrm{B}^{1,2}_{3,2}$), our bounds reduce the log gap by $37.74\%$ on average. On $\mathrm{U}_{2,2}$, where optimal BIC revenue strictly exceeds optimal DSIC revenue \citep{atashbar2026bayesian,yin2026optimalmultiitemauctionscost}, their DSIC bound ($0.892$) lies below our BIC bound ($0.8939$), which falls within the interval $[0.8936,0.8940]$ of \citet{atashbar2026bayesian}. On $\mathrm{U}_{3,2}$, our BIC upper bound ($1.1193$) reduces the gap to the common DSIC estimate by $2.41\%$ relative to their DSIC upper bound ($1.120$). On $\mathrm{B}^{1,2}_{2,2}$ and $\mathrm{B}^{1,2}_{3,2}$ (where their entries are discrete-grid bounds), our continuous bounds reduce the gap by $92.38\%$ and $69.04\%$. Both $\mathrm{U}_{3,2}$ and $\mathrm{B}^{1,2}_{3,2}$ finish in $0.99$ seconds end-to-end on CPU, over $1000\times$ faster than the $5$--$10$ hours reported for their largest training runs. The comparison uses different hardware and timing scopes. It compares time to certification with reported training time and gives no hardware-controlled speedup estimate. Improve compares the published numbers and does not transfer a DSIC or discrete guarantee to the continuous BIC problem.

\input{Contents/Floats/tab_exp-ec-comparison.tex}

\paragraph{Larger settings and diverse distributions.}
\Cref{tab:exp-iid-items,tab:exp-asymmetric-items,tab:exp-dependent-items} evaluate scalability up to $10\times 10$ across i.i.d., asymmetric, and correlated distributions against expected social surplus $z=\sum_{j=1}^m\bbE[\max_{i\in[n]} V_{ij}]$. Across all 32 multi-buyer, multi-item settings in \cref{tab:exp-ec-comparison,tab:exp-iid-items,tab:exp-asymmetric-items,tab:exp-dependent-items}, our certified bounds achieve an average Gap of $3.52\%$ over the best-available DSIC revenue estimates, compared with $28.63\%$ for social surplus. On the 15 i.i.d.\ settings in \cref{tab:exp-iid-items}, our method closes $72.91\%$--$96.12\%$ of the surplus gap, reaching $2.28\%$ Gap on $\mathrm{U}_{10,10}$. On asymmetric uniform items (\cref{tab:exp-asymmetric-items}), the Gap is $0.01\%$ on $A^{1/4,7/16}_{1,2}$ and at most $6.06\%$ elsewhere. On dependent items (\cref{tab:exp-dependent-items}), the Gap is $0.02\%$ on $\mathrm{DS}_{1,2}$ and $0.50\%$--$4.19\%$ on Fr\'echet mixtures up to $10\times 10$, while reaching $8.09\%$ on $\mathrm{DS}_{3,5}$ and $10.86\%$ on $\mathrm{DS}_{10,10}$.

\input{Contents/Floats/tab_exp-iid-items.tex}
\input{Contents/Floats/tab_exp-asymmetric-items.tex}
\input{Contents/Floats/tab_exp-dependent-items.tex}

\paragraph{Runtime and resolution sensitivity.}
End-to-end certification completes in $1.96$ seconds on $\mathrm{U}_{2,2}$, $10.18$ seconds on $\mathrm{U}_{10,10}$, and $2.00$ seconds on $\mathrm{DS}_{10,10}$ (\cref{app:experiments}). On high-dimensional simplices ($\mathrm{DS}_{3,5},\mathrm{DS}_{10,10}$), refining the coarse grid $L$ or increasing intercept subdivisions and Border price tiers narrows the certified bound only moderately (to $1.1257$ and $2.1025$; \cref{app:experiments}), so these refinements alone do not close the gap. This comparison cannot separate relaxation slack from suboptimality of the auctions.

\subsection{Finite-sample confidence upper bounds}
Replacing exact marginal integrals in \cref{thm:general-price-bound} with a simultaneous Dvoretzky--Kiefer--Wolfowitz confidence band \citep{massart1990tight} in rank coordinates yields valid $1-\alpha$ upper bounds from $B$ buyer vectors with all $Bm$ values i.i.d.\ from an unknown marginal (\cref{app:finite-sample}). Across four $3\times 10$ i.i.d.\ priors ($\mathrm{U},\mathrm{B}^{1,2},\mathrm{B}^{0.5,0.5},\mathrm{I}$), $B=2\times 10^6$ buyer vectors produce $95\%$ upper confidence bounds for each setting. The bounds exceed their matched known-prior counterparts by $0.09\%$ on average ($0.04\%$--$0.14\%$, \cref{app:experiments}).
\endgroup

%% file: Contents/Floats/tab_exp-known-optima.tex
\begingroup
\begin{table}[htbp]
\caption{Sanity check on known optima. The Straight-Jacket Auction is optimal for five and ten items \citep{basford2026optimalitystraightjacketauction}. The corresponding revenues are rounded values from Figure~8 of \citet{dutting2024optimal}.}
\label{tab:exp-known-optima}
\centering\small\setlength{\tabcolsep}{3.0pt}
\begin{tabular}{@{}lrrr@{}}
\toprule
Setting & Ours & OPT & Gap (\%)\\
\midrule
$\mathrm{U}_{1,1}$ & 0.2500 & 0.2500 & 0.00\\
$\mathrm{U}_{1,2}$ & 0.5492 & 0.5492 & 0.00\\
$\mathrm{U}_{1,5}$ & 1.5775 & 1.576\phantom{0} & 0.09\\
$\mathrm{U}_{1,10}$ & 3.4847 & 3.478\phantom{0} & 0.19\\
$\mathrm{U}_{3,1}$ & 0.5313 & 0.5313 & 0.01\\
\bottomrule
\end{tabular}
\end{table}
\endgroup

%% file: Contents/Floats/tab_exp-ec-comparison.tex
\begingroup
\begin{table}[htbp]
\caption{Comparison with \citet{jiang2026duality} (EC 2026). Their uniform bounds apply to continuous DSIC auctions, while their $\mathrm{B}^{1,2}$ entries come from discrete grids.}
\label{tab:exp-ec-comparison}
\centering\renewcommand{\arraystretch}{1.12}\small\setlength{\tabcolsep}{1.7pt}
\begin{tabular}{@{}lrr@{\hspace{7pt}}rrr@{}}
\toprule
Setting & Ours & Lower & EC 2026 & Gap (\%) & Improve (\%)\\
\midrule
$\mathrm{U}_{1,2}$ & 0.5492 & 0.5492 & 0.552 & 0.00 & 99.05\\
$\mathrm{U}_{2,2}$ & 0.8939 & 0.8773\rlap{$^{\ddagger}$} & 0.892 & 1.88 & -12.88\\
$\mathrm{U}_{3,2}$ & 1.1193 & 1.0895 & 1.120 & 2.69 & 2.41\\
$\mathrm{B}^{1,2}_{2,2}$ & 0.5598 & 0.5575\rlap{$^{\dagger}$} & 0.588 & 0.41 & 92.38\\[1.5pt]
$\mathrm{B}^{1,2}_{3,2}$ & 0.7231 & 0.7072 & 0.760 & 2.23 & 69.04\\
\bottomrule
\end{tabular}
\par\smallskip\footnotesize $^{\ddagger}$DSIC lower bound from \citet[Theorem~1]{sun2026randomizedmenumechanismtwobidder}.\quad $^{\dagger}$GemNet estimate \citep{wang2024gemnet}.
\end{table}
\endgroup

%% file: Contents/Floats/tab_exp-iid-items.tex
\begingroup
\begin{table}[htbp]
\caption{Additional i.i.d.\ item settings. Improve is measured against expected social surplus.}
\label{tab:exp-iid-items}
\centering\renewcommand{\arraystretch}{1.04}\small\setlength{\tabcolsep}{2.4pt}
\begin{tabular}{@{}lrrrr@{}}
\toprule
Setting & Ours & Lower & Gap (\%) & Improve (\%)\\
\midrule
$\mathrm{U}_{3,5}$ & 2.9975 & 2.8549 & 4.88 & 82.12\\
$\mathrm{U}_{3,10}$ & 6.2802 & 5.9185 & 5.93 & 74.95\\
$\mathrm{U}_{10,5}$ & 4.1832 & 4.1163 & 1.61 & 83.73\\
$\mathrm{U}_{10,10}$ & 8.4708 & 8.2795 & 2.28 & 75.57\\
$\mathrm{B}^{1,2}_{3,5}$ & 1.9759 & 1.8936 & 4.25 & 88.19\\
$\mathrm{B}^{1,2}_{10,5}$ & 3.0898 & 3.0269 & 2.06 & 88.99\\
$\mathrm{B}^{1,2}_{3,10}$ & 4.2040 & 3.9878 & 5.28 & 82.88\\
$\mathrm{B}^{0.5,0.5}_{2,2}$ & 0.9348 & 0.9171 & 1.92 & 95.51\\
$\mathrm{B}^{0.5,0.5}_{3,5}$ & 3.1794 & 3.0175 & 5.23 & 81.78\\
$\mathrm{B}^{0.5,0.5}_{10,5}$ & 4.5709 & 4.4988 & 1.59 & 77.12\\
$\mathrm{B}^{0.5,0.5}_{3,10}$ & 6.6672 & 6.2192 & 6.95 & 72.91\\
$\mathrm{I}_{2,2}$ & 0.4853 & 0.4735 & 2.47 & 96.12\\
$\mathrm{I}_{3,5}$ & 1.8205 & 1.7397 & 4.54 & 89.36\\
$\mathrm{I}_{10,5}$ & 3.1803 & 3.0346 & 4.69 & 81.36\\
$\mathrm{I}_{3,10}$ & 3.9226 & 3.7159 & 5.41 & 85.01\\
\bottomrule
\end{tabular}
\end{table}
\endgroup

%% file: Contents/Floats/tab_exp-asymmetric-items.tex
\begingroup
\begin{table}[htbp]
\caption{Independent items with asymmetric uniform marginals $A^{a,b}_{n,m}$. Improve uses expected social surplus.}
\label{tab:exp-asymmetric-items}
\centering\renewcommand{\arraystretch}{1.08}\small\setlength{\tabcolsep}{2.4pt}
\begin{tabular}{@{}lrrrr@{}}
\toprule
Setting & Ours & Lower & Gap (\%) & Improve (\%)\\
\midrule
$A^{0,0.5}_{2,2}$ & 0.6647 & 0.6492 & 2.36 & 94.55\\
$A^{0,0.5}_{3,5}$ & 2.2505 & 2.1181 & 6.06 & 78.62\\
$A^{0,0.5}_{10,5}$ & 3.1459 & 3.0850 & 1.95 & 80.43\\
$A^{1/4,7/16}_{1,2}$ & 0.6112 & 0.6111\rlap{$^{*}$} & 0.01 & --\\
$A^{1/4,7/16}_{2,2}$ & 0.8666 & 0.8505 & 1.87 & 93.31\\
$A^{1/4,7/16}_{3,5}$ & 2.6461 & 2.5472 & 3.81 & 77.09\\
$A^{1/4,7/16}_{10,5}$ & 3.2134 & 3.1773 & 1.13 & 81.81\\
\bottomrule
\end{tabular}
\par\smallskip $^{*}$The exact optimum is $11/18$.
\end{table}
\endgroup

%% file: Contents/Floats/tab_exp-dependent-items.tex
\begingroup
\begin{table}[htbp]
\caption{Dependent items under the uniform simplex ($\mathrm{DS}$) and Fr\'echet mixture ($\mathrm{DF}^{\rho}$) laws. Improve uses expected social surplus.}
\label{tab:exp-dependent-items}
\centering\renewcommand{\arraystretch}{1.08}\small\setlength{\tabcolsep}{2.4pt}
\begin{tabular}{@{}lrrrr@{}}
\toprule
Setting & Ours & Lower & Gap (\%) & Improve (\%)\\
\midrule
$\mathrm{DS}_{1,2}$ & 0.3850 & 0.3849\rlap{$^{*}$} & 0.02 & --\\
$\mathrm{DS}_{2,2}$ & 0.6275 & 0.6116 & 2.55 & 93.96\\
$\mathrm{DS}_{3,5}$ & 1.1310 & 1.0431 & 8.09 & 75.37\\
$\mathrm{DS}_{10,10}$ & 2.1254 & 1.9066 & 10.86 & 58.93\\
$\mathrm{DF}^{0.5}_{3,5}$ & 2.8437 & 2.7269 & 4.19 & 86.84\\
$\mathrm{DF}^{0.5}_{10,10}$ & 8.3548 & 8.2183 & 1.65 & 83.68\\
$\mathrm{DF}^{0.9}_{3,5}$ & 2.6965 & 2.6655 & 1.16 & 96.61\\
$\mathrm{DF}^{0.9}_{10,10}$ & 8.2235 & 8.1827 & 0.50 & 95.28\\
\bottomrule
\end{tabular}
\par\smallskip $^{*}$The exact optimum is $2/(3\sqrt{3})$.
\end{table}
\endgroup

%% file: Contents/Components/5_Conclusion.tex
\begingroup
\section{Conclusion}
\label{sec:conclusion}

A seller can bound the revenue of every feasible BIC auction by pricing the supply of each item and accounting for the utility that truthful reporting requires. The prices and utility shares can be fitted on a finite grid. The guarantee comes from checking the resulting inequalities over the full valuation distribution. This separation makes it possible to use the same certificate after an LP solve or a projected search.

The main limitation is the loss of incentive constraints across coordinates. With two perfectly correlated uniform values and one buyer, even the best coordinatewise bound is twice the optimum (\cref{lem:perfect-correlation-gap}). Using the diagonal direction restores information lost on coordinate lines. For the ten-dimensional simplex the gap to the empirical DSIC reference remains $10.86\%$. Additional directions and comparisons between cells may help in this regime. Computational costs also grow quickly when the items lack symmetry. The general theorem requires independent buyers, and the finite-sample guarantee additionally requires independent and identically distributed item values.
\endgroup

%% file: Contents/Components/A_RelatedWorks.tex
\begingroup
\section{Related Works}
\label[appendix]{app:related}

\paragraph{Optimal multi-item auctions.}
\citet{myerson1981optimal} characterizes the revenue-optimal single-item auction under independent private values. With multiple items, explicit characterizations are known primarily for a single buyer \citep{manelli2006bundling,pavlov2011optimal,daskalakis2017strong,yao2017dominant,giannakopoulos2018duality}, where optimal mechanisms often require bundling and randomization. \citet{daskalakis2017strong} establish strong duality for a multi-good monopolist via optimal transport, and \citet{kolesnikov2022beckmann} extend Beckmann's formulation to multi-bidder Bayesian auctions and prove convergence of discretized LPs as the grid is refined. Under i.i.d.\ uniform values, \citet{yin2026optimalmultiitemauctionscost} characterizes optimal BIC auctions and shows that restricting to DSIC strictly reduces optimal revenue whenever $n,m\ge 2$. Our work complements these analyses with a finite price LP followed by independent verification under the continuous prior, tested up to $10\times 10$.

\paragraph{Reduced forms, linear programming, and symmetry.}
\citet{border1991implementation} characterizes implementable single-item interim allocation rules via subset supply inequalities. For finite type spaces, \citet{cai2012algorithmic} and \citet{alaei2019efficient} optimize over reduced forms via separation oracles, while \citet{cai2016duality} develop a unified duality framework for Bayesian mechanism design. Automated mechanism design solves LPs directly over finite type profiles \citep{conitzer2002complexity,sandholm2003automated,sandholm2015automated}. Rounding the prior can move revenue in either direction. For a single uniform buyer and one item, rounding every value down to zero gives revenue zero and rounding every value up to one gives revenue one, compared with the continuous optimum $1/4$. Our price-envelope relaxation operates directly on the continuous law and certifies continuum suprema independently of the fitting grid. \citet{daskalakis2012symmetries} leverage symmetries to compress finite-type computation; our orbit reduction applies the same principle to dual price-envelope LPs.

\paragraph{Differentiable economics and auction learning.}
Deep learning approaches such as RegretNet \citep{dutting2019optimal,dutting2024optimal} learn high-revenue auctions with approximate incentive compatibility via regret penalties. Approaches designed to enforce truthfulness include MenuNet \citep{shen2019automated}, randomized and deterministic affine maximizers \citep{curry2023differentiable,duan2023scalable,duan2026objective,ma2027learning}, GemNet \citep{wang2024gemnet}, and discretization-free pricing networks \citep{ma2026learning}. For any feasible DSIC auction satisfying ex-post IR, its true expected revenue is a lower bound on the BIC optimum. Revenue estimates from a finite test set are subject to sampling error.

\paragraph{Certified revenue bounds.}
\citet{jiang2026duality} combine duality with deep learning to certify DSIC revenue upper bounds, training neural flow duals on discretized grids and lifting them to continuous uniform distributions up to 3 buyers and 2 items. For two buyers and two i.i.d.\ uniform items, \citet{atashbar2026bayesian} certifies tight BIC revenue bounds $[0.8936,0.8940]$, \citet{atashbar2026dsic} places optimal DSIC revenue in $[0.87697,0.87792]$, and \citet{sun2026randomizedmenumechanismtwobidder} raises the DSIC lower bound to $0.87734$ via randomized menus. Our unified price-envelope framework extends certified continuous BIC upper bounds to 10 buyers, 10 items, and non-uniform, asymmetric, and correlated priors, including distributions with a singular component.

In a separate calculation for uniform values, \citet[Table~1]{atashbar2026general} derives a radial BIC upper bound of $1.140780$ for three buyers and two items. With the same prior our upper bound is $1.119257$ (\cref{tab:exp-runtime-metadata}). This comparison uses the Bayesian bound in that table. The general DSIC bounds of the same paper apply to a smaller class of mechanisms.
\endgroup

%% file: Contents/Components/B_OmittedProofs.tex
\begingroup
\section{Omitted Proofs}
\label[appendix]{app:proofs}

\input{Contents/Proofs/prf_lem_dsic-implies-bic.tex}
\input{Contents/Proofs/prf_prop_border-characterization.tex}
\input{Contents/Proofs/prf_prop_border-price.tex}
\input{Contents/Proofs/prf_prop_general-threshold.tex}
\input{Contents/Proofs/prf_thm_general-price-bound.tex}
\input{Contents/Proofs/prf_thm_continuous-certification.tex}
\input{Contents/Proofs/prf_prop_item-symmetry.tex}
\input{Contents/Proofs/prf_thm_orbit-reduction.tex}
\endgroup

%% file: Contents/Proofs/prf_lem_dsic-implies-bic.tex
\begingroup
\begin{proof}[Proof of \cref{lem:dsic-implies-bic}]
\label{prf:lem:dsic-implies-bic}
Let $(a,p)$ be a feasible DSIC and ex-post IR mechanism. Fix buyer $i\in[n]$ and types $t,t'\in\calV$. Taking the expectation of \eqref{eq:dsic} over opposing types $v_{-i}\sim F^{n-1}$ gives
\[
t\cdot\bbE_{v_{-i}}[a_i(t,v_{-i})]-\bbE_{v_{-i}}[p_i(t,v_{-i})]\ \ge\ t\cdot\bbE_{v_{-i}}[a_i(t',v_{-i})]-\bbE_{v_{-i}}[p_i(t',v_{-i})].
\]
By definition of $x_i$ and $u_i$, the left side is $u_i(t)$ and the right side equals $u_i(t')+(t-t')\cdot x_i(t')$, establishing \eqref{eq:bic}. Similarly, taking the expectation of the ex-post IR inequality $t\cdot a_i(t,v_{-i})-p_i(t,v_{-i})\ge 0$ over $v_{-i}$ yields $u_i(t)\ge 0$. Since every feasible DSIC, ex-post IR mechanism is feasible in the BIC, interim-IR class with the same expected revenue, $\OPT^{\mathrm{DSIC}}(n,m,F)\le\OPT^{\mathrm{BIC}}(n,m,F)$.
\end{proof}
\endgroup

%% file: Contents/Proofs/prf_prop_border-characterization.tex
\begingroup
\begin{proof}[Proof of \cref{prop:border-characterization}]
\label{prf:prop:border-characterization}
For necessity, suppose $x$ is implemented by an ex-post feasible, bidder-symmetric allocation rule $a$. Fix item $j\in[m]$ and a measurable set $A\subseteq\calV$. Because $\sum_{i=1}^n a_{ij}(v)\le 1$ pointwise and the sum over buyers with $v_i\in A$ can be positive only when at least one buyer lies in $A$, we have
\[
\sum_{i=1}^n a_{ij}(v)\one\{v_i\in A\}\ \le\ \one\Big\{\exists\,i\in[n]:v_i\in A\Big\}.
\]
Taking expectations over $v\sim F^n$ and using symmetry and independence across buyers yields $n\,\bbE[x_j(V)\one\{V\in A\}]\le 1-(1-\Pr(V\in A))^n$, which is \eqref{eq:border}.

For sufficiency, fix $j$ and work in the Hilbert space $L^2(F^n)^n$. The set of buyer-symmetric single-item allocations satisfying nonnegativity and unit supply almost surely is bounded, convex and norm closed. Closure follows by taking an almost surely convergent subsequence of a norm-convergent sequence. The set is therefore weakly compact. Taking the interim expectation for one buyer is bounded linear by conditional Jensen. Its image $\mathcal K$ in $L^2(F)$ is weakly compact and convex, hence norm closed.

If $x_j\notin\mathcal K$, strict separation gives $g\in L^2(F)$ with $\bbE[g(V)x_j(V)]>\sup_{y\in\mathcal K}\bbE[g(V)y(V)]$. By symmetry the latter supremum equals $\bbE[\max_i(g(V_i))_+]/n$. Indeed the sum of the scores times the allocations never exceeds the largest positive score, and awarding the item to a highest positive scorer with uniform tie-breaking attains it. But \eqref{eq:border} for $\{g>t\}$ gives
\[
 n\bbE[g(V)x_j(V)]\le n\int_0^\infty\bbE[x_j(V)\one\{g(V)>t\}]\,\dd t
 \le \int_0^\infty [1-\Pr(g(V)\le t)^n]\,\dd t
 =\bbE[\max_i(g(V_i))_+].
\]
The last equality uses independence and integration of the tail probability. This contradicts separation. Thus $x_j\in\mathcal K$. Choose measurable versions, withhold on the null set of infeasible profiles, and average over buyer permutations to ensure pointwise symmetry. Combining these rules across items preserves unit supply for each item.

Finally, to verify that \eqref{eq:reduced-opt} equals $\OPT^{\mathrm{BIC}}(n,m,F)$, let $E\subseteq\calV$ be the $F$-null set on which the induced interim allocation differs from $x$. Modify $a$ on profiles where exactly one buyer reports $t\in E$ by assigning item $j$ to that buyer with probability $x_j(t)$ and $0$ to all others, and assign nothing whenever two or more buyers report in $E$. Because opponents fall outside $E$ almost surely, the modified allocation implements $x(t)$ at every $t\in\calV$. Setting payments $p_i(v)=v_i\cdot x(v_i)-u(v_i)$ achieves interim utility $u(t)$ for every report, ensuring BIC, interim IR, and expected revenue \eqref{eq:rev}.
\end{proof}
\endgroup

%% file: Contents/Proofs/prf_prop_border-price.tex
\begingroup
\begin{proof}[Proof of \cref{prop:border-price}]
\label{prf:prop:border-price}
Fix item $j\in[m]$ and any threshold $t\in[0,1)$. Let $S_t=\{v\in\calV:x_j(v)>t\}$ and $z=\Pr(V\in S_t)\in[0,1]$. By Border's condition \eqref{eq:border}, applied to this level set,
\[
\bbE\big[(x_j(V)-t)_+\big]\ =\ \bbE\big[x_j(V)\one\{V\in S_t\}\big]-tz\ \le\ \frac{1-(1-z)^n}{n}-tz\ \le\ G_n(t).
\]
For $n=1$, the concave function $z\mapsto(1-t)z$ attains $G_1(t)=1-t$ at $z=1$; for $n\ge 2$, the derivative of $[1-(1-z)^n]/n-tz$ $(1-z)^{n-1}-t$ vanishes at $z^\star=1-t^{1/(n-1)}\in(0,1]$, yielding $G_n(t)=\frac{1}{n}-t+\frac{n-1}{n}t^{\frac{n}{n-1}}$.

Next, for any scalar $x\in[0,1]$, using $\lambda_{j,-1}=0$ and $(x-t_H)_+=0$,
\[
\int_0^x\lambda_j(q)\,\dd q
=\sum_{h=0}^{H-1}\lambda_{j,h}\big((x-t_h)_+-(x-t_{h+1})_+\big)
=\sum_{h=0}^{H-1}(\lambda_{j,h}-\lambda_{j,h-1})(x-t_h)_+.
\]
Evaluating at $x=x_j(V)$, taking expectations, and using $\lambda_{j,h}-\lambda_{j,h-1}\ge 0$ together with $\bbE[(x_j(V)-t_h)_+]\le G_n(t_h)$ yields
\[
\begin{aligned}
 &\bbE[V_j x_j(V)]-\bbE\Big[\int_0^{x_j(V)}(V_j-\lambda_j(q))\,\dd q\Big]\\
 &\qquad=\sum_{h=0}^{H-1}(\lambda_{j,h}-\lambda_{j,h-1})\bbE[(x_j(V)-t_h)_+]\\
 &\qquad\le\sum_{h=0}^{H-1}(\lambda_{j,h}-\lambda_{j,h-1})G_n(t_h),
\end{aligned}
\]
which rearranges to \eqref{eq:border-price}.
\end{proof}
\endgroup

%% file: Contents/Proofs/prf_prop_general-threshold.tex
\begingroup
\begin{proof}[Proof of \cref{prop:general-threshold}]
\label{prf:prop:general-threshold}
By \eqref{eq:bic}, $u(v)=\sup_{w\in\calV}\{u(w)+(v-w)\cdot x(w)\}$, with equality at $w=v$. Each affine function has slope of $\ell_\infty$ norm at most one. Thus the supremum is convex and $|u(v)-u(w)|\le\|v-w\|_1$. This uses the full report domain in \cref{sec:model}, even when the support is smaller.

Fix $j,z$ and abbreviate $X(s)=x_j(s,z)$ and $b(s)=u(s,z)$. Applying \eqref{eq:bic} in both directions to $a<s$ gives
\[
 (s-a)X(a)\le b(s)-b(a)\le(s-a)X(s).
\]
Hence $X$ is nondecreasing. Summing over a partition of $[0,s]$ bounds $b(s)-b(0)$ between the lower and upper sums of $X$. Their difference is at most the mesh times $X(s)-X(0)$, so $b(s)-b(0)=\int_0^s X(y)\,\dd y$.

For each $q$, the set where $X>q$ is $(\theta,1]$ or $[\theta,1]$, including the empty set when $\theta=1$ and the tail is open. Its indicator integrates over $q$ to $X(s)$ pointwise, including jumps. For $0<a\le1$, the event $\theta_j(q,z)<a$ is the union over rational $y\in[0,a)$ of $\{x_j(y,z)>q\}$, so the threshold is measurable. Tonelli's theorem now gives
\[
 \int_0^s X(y)\,\dd y
 =\int_0^1\int_0^s\one\{y\in D_j(q,z)\}\,\dd y\,\dd q
 =\int_0^1(s-\theta_j(q,z))_+\,\dd q.
\]
In the inner length integral the endpoint has zero length. In an expectation under $K_{j,z}$ it can have positive mass, so we retain both choices in \eqref{eq:general-phi}.
\end{proof}
\endgroup

%% file: Contents/Proofs/prf_thm_general-price-bound.tex
\begingroup
\begin{proof}[Proof of \cref{thm:general-price-bound}]
\label{prf:thm:general-price-bound}
For a symmetric normalized mechanism write $R$ for its total revenue. By \eqref{eq:utility-split} and \cref{prop:border-price},
\begin{equation}
\frac{R}{n}\le\sum_j\Big(C_j(\lambda_j)+\bbE_{Z\sim F_{-j}}[T_j(Z)]\Big),\quad
T_j(z)=\bbE_{S\sim K_{j,z}}\!\left[
\int_0^{x_j(S,z)}(S-\lambda_j(q))\,\dd q-\alpha_j(S,z)u(S,z)\right].
\label{eq:gen-prf-1}
\end{equation}
For each $(q,z)$ let $\tau_j(q,z)$ describe the actual tail $D_j(q,z)$, including membership of its endpoint. Substituting both identities of \cref{prop:general-threshold} and using Fubini gives
\begin{align*}
T_j(z)
 &=-u(0,z)c_j(z)+\sum_{h=0}^{H-1}\int_{t_h}^{t_{h+1}}
 g_{jh}(z,\tau_j(q,z))\,\dd q\\
 &\le -u(0,z)c_j(z)+\sum_{h=0}^{H-1}\Delta_h\Phi_{jh}(z).
\end{align*}
Indeed, the allocation term at height $q$ uses exactly $\one\{S\in D_j(q,z)\}$. The utility term at this height is $\alpha_j(S,z)(S-\theta_j(q,z))_+$. Prices are finite and the absolute value of the combined integrand is bounded by $1+\lambda_{j,H-1}+|\alpha_j(S,z)|$, integrable for almost every line and in the joint law. Each open tail can be approached by rational thresholds from above and each closed tail from below, adding $0$ and $1$ explicitly. Dominated convergence therefore reduces the supremum to a countable one. Its measurability follows from the probability kernel, and the same integrable bound controls the supremum after conditional expectation.

Since $u(0,z)\ge0$ and $c_j(z)\ge0$ almost surely, the boundary term is nonpositive. Integrating over $z$ in \eqref{eq:gen-prf-1} proves the bound for this mechanism. Buyer symmetrization preserves revenue and normalization weakly increases it. Taking the supremum over all feasible BIC, interim-IR mechanisms proves \eqref{eq:general-upper}.
\end{proof}
\endgroup

%% file: Contents/Proofs/prf_thm_continuous-certification.tex
\begingroup
\begin{proof}[Proof of \cref{thm:continuous-certification}]
\label{prf:thm:continuous-certification}
Fix a normalized symmetric mechanism. The discrepancy in \eqref{eq:utility-split} from using the proposed shares is
\[
\bbE_{V\sim F}\!\left[\left(\sum_j\widehat\alpha_j(V)-1\right)u(V)\right]
\le m\sum_{\mathbf s:w_{\mathbf s}>0}w_{\mathbf s}
\left(\sum_j\widehat a_{\mathbf s,j}/w_{\mathbf s}-1\right)_+
=m\sum_{\mathbf s}\delta_{\mathbf s},
\]
by \eqref{eq:normal}. Apply \eqref{eq:gen-prf-1} with this extra allowance. The calculation of $T_j$ up to its first inequality uses neither conservation nor the sign of $\widehat c_j$. On each positive-mass transverse cell, it yields
\begin{align*}
w_{jr}\bbE_{jr}[T_j(V_{-j})]
 &\le -w_{jr}\bbE_{jr}[u(0,V_{-j})\widehat c_j(V_{-j})]
     +w_{jr}\sum_h\Delta_h\bbE_{jr}[\widehat\Phi_{jh}(V_{-j})]\\
 &\le m\eta_{jr}+w_{jr}\sum_h\Delta_h\overline\Phi_{jrh}.
\end{align*}
The second inequality uses $-bc\le m(-c)_+$ for $b\in[0,m]$. Summing over $r$ recovers the unconditional expectation for each item. Adding the supply costs and conservation allowance and taking the revenue supremum proves \eqref{eq:cert-upper}.

For independent items, $\widehat c_j(z)=\sum_i\widehat a_{(i,r),j}/w_{jr}$ almost surely on the cell. In general this ratio is only $\bbE_{jr}[\widehat c_j(V_{-j})]$. Taking its negative part can understate the allowance by Jensen's inequality. A conservative alternative follows from conditional Jensen,
$\eta_{jr}\le \sum_i(-\widehat a_{(i,r),j})_+$.

For the one-item example in \cref{sec:grid-cert}, both intervals have width $1/2$. The utility share is one, so the payoff is $(\theta-\lambda_{1,h})(1-\theta)$. The supply cost is $(1/2)G_2(1/2)=1/16$. The two fitted envelopes give total $2(1/16+1/8)=3/8$. Maximizing the second quadratic at $3/4$ adds $2(1/2)(1/16)=1/16$. With a reserve of $1/2$, exactly one bidder qualifies with probability $1/2$ and pays $1/2$. Both qualify with probability $1/4$ and pay in total the smaller of two independent uniform draws on $[1/2,1]$, of mean $1/2+\int_{1/2}^1 4(1-s)^2\,\dd s=2/3$. Revenue is $1/4+1/6=5/12$.
\end{proof}
\endgroup

%% file: Contents/Proofs/prf_prop_item-symmetry.tex
\begingroup
\begin{proof}[Proof of \cref{prop:item-symmetry}]
\label{prf:prop:item-symmetry}
Let $(a,p)$ be any feasible BIC, interim-IR mechanism. For each item permutation $\pi\in S_m$, define the permuted mechanism $(a^\pi,p^\pi)$ by permuting each buyer's reported item values via $\pi$, running $(a,p)$, and applying $\pi^{-1}$ to the resulting item allocations while keeping payments unchanged. Because $F$ is invariant under $\pi$, the distribution of permuted opposing profiles equals $F^{n-1}$, so $(a^\pi,p^\pi)$ is feasible, BIC, interim IR, and earns the same expected revenue as $(a,p)$. Uniformly averaging $(a^\pi,p^\pi)$ over all $\pi\in S_m$ preserves ex-post feasibility, BIC, interim IR, and expected revenue while making the mechanism item-symmetric. Hence restricting to item-symmetric mechanisms does not alter $\OPT^{\mathrm{BIC}}(n,m,F)$.
\end{proof}
\endgroup

%% file: Contents/Proofs/prf_thm_orbit-reduction.tex
\begingroup
\begin{proof}[Proof of \cref{thm:orbit-reduction}]
\label{prf:thm:orbit-reduction}
Because $F$ and the coarse and fine grids are invariant under all item permutations $\pi\in S_m$, each permutation $\pi$ induces an action on feasible tuples $(\lambda,a,y)$ of \eqref{eq:finite-price-lp} via $(\pi\lambda)_{j,h}=\lambda_{\pi^{-1}(j),h}$, $(\pi a)_{\mathbf s,j}=a_{\pi^{-1}\mathbf s,\pi^{-1}(j)}$, and $(\pi y)_{jrh}=y_{\pi^{-1}(j),\pi^{-1}(r),h}$ that preserves all constraints and the objective value. If $(\lambda^\star,a^\star,y^\star)$ is optimal for \eqref{eq:finite-price-lp}, then by convexity and linearity of the LP the orbit average $(\bar\lambda,\bar a,\bar y)=\frac{1}{m!}\sum_{\pi\in S_m}\pi(\lambda^\star,a^\star,y^\star)$ is feasible, $S_m$-invariant, and achieves the exact same optimal value. Conversely, any feasible solution to the reduced orbit LP extends uniquely by permutation to an $S_m$-invariant feasible solution of \eqref{eq:finite-price-lp} with identical objective value. Since each coarse orbit is uniquely indexed by a sorted multiset $1\le s_1\le\cdots\le s_m\le L$ and each transverse line orbit by $1\le r_1\le\cdots\le r_{m-1}\le L$, there are at most $\binom{L+m-1}{m}$ coarse representatives and at most $\binom{L+m-2}{m-1}$ transverse line orbits.
\end{proof}
\endgroup

%% file: Contents/Components/C_OmittedExperimentalDetails.tex
\begingroup
\section{Omitted Experimental Details}
\label[appendix]{app:experiments}

\subsection{Benchmark configurations and runtimes}
All 39 benchmarks in \cref{tab:exp-known-optima,tab:exp-ec-comparison,tab:exp-iid-items,tab:exp-asymmetric-items,tab:exp-dependent-items} are executed on an Apple M3 Pro (36~GiB unified memory, Python 3.14.10, NumPy 2.5.5, SciPy 1.18.1, python-flint/Arb, COPT 8.0.7 \citep{copt}). Both appearances of $\mathrm{U}_{1,2}$ use the same certified run. For symmetric product laws ($\mathrm{U},\mathrm{B}^{1,2},\mathrm{B}^{0.5,0.5},\mathrm{I}$) and Fr\'echet mixtures ($\mathrm{DF}^\rho$), we use either the COPT price-envelope LP (including optional affine coupling IC on $\mathrm{I}_{2,2},\mathrm{I}_{3,5}$) or projected L-BFGS search over $(\lambda,a)$; asymmetric uniform ($A^{a,b}$) and simplex ($\mathrm{DS}$) settings use the COPT price-envelope LP. We verify the proposed prices using \cref{thm:continuous-certification} and the extensions in \cref{app:implementation}. \Cref{tab:exp-runtime-metadata} reports all 39 grids, solver modes, timings, and certified continuous upper bounds.

We use equal widths on each marginal support, with three adjustments. For $\mathrm{I}$, we split at $3/8$ and use $\lfloor 3L/8+1/2\rfloor$ equal intervals to its left and the remaining intervals to its right. For $\mathrm{B}^{0.5,0.5}_{2,2}$ we use equal marginal probabilities. For $\mathrm{U}_{10,5}$, $\mathrm{U}_{10,10}$, $\mathrm{B}^{1,2}_{10,5}$ and $\mathrm{B}^{0.5,0.5}_{10,5}$ we use marginal quantiles at $1-(1-i/L)^{1.6}$, $i=0,\ldots,L$. The allocation cutoffs are $t_h=(h/H)^p$. For the asymmetric and simplex LPs, $p=1$. For symmetric product LPs, $p=1.35$ for $n<6$ and $p=2$ otherwise. For projected searches, $p=1.3$ for $n<5$ and $p=2$ otherwise. Simplex cap interpolation uses spacing $1/(2L)$.

\input{Contents/Floats/tab_exp-runtime-metadata.tex}

\subsection{Simplex resolution diagnostics}
On the uniform simplex $\mathrm{DS}_{n,m}$, the probability mass falling in boundary-truncated coarse cells rises from $3.03\%$ at $m=2$ ($L=33$) to $55.33\%$ at $m=5$ ($L=14$) and $99.25\%$ at $m=10$ ($L=13$). \Cref{tab:exp-ds-diagnostics} varies the coarse mesh or the intercept and price resolution while keeping the distribution fixed. Finer intercepts and prices reduce the two upper bounds by $0.005383$ and $0.022897$, respectively. The reductions are small relative to the differences between our upper bounds and the observed DSIC revenues.

\input{Contents/Floats/tab_exp-ds-diagnostics.tex}

\subsection{DSIC reference revenues and analytic checks}
To evaluate DSIC gaps when closed-form optima are unavailable, we train equal-weight deterministic affine maximizer auctions (AMA for exchangeable items with $m\le 5$ and bundle-indexed boosts for asymmetric items) and virtual-valuation combinatorial auctions (VVCA for $m>5$). For fixed boosts $b(a)$, let $S_{-i}$ be the same maximum restricted to allocations giving buyer $i$ nothing. An exact maximizer $a^*$ with fixed tie-breaking and the following payments give DSIC and ex-post IR.
\[
S(v)=\max_a\Big\{\sum_{i=1}^n v_i\cdot a_i+b(a)\Big\},\qquad
p_i(v)=S_{-i}(v_{-i})-\sum_{k\ne i}v_k\cdot a_k^*(v)-b(a^*(v)).
\]
Every report allows the outcome defining $S_{-i}$ as a feasible alternative. With opponents fixed, truthful utility is $S(v)-S_{-i}(v_{-i})\ge0$, and any misreport chooses an allocation whose true boosted surplus is at most $S(v)$. Parameters are searched via scrambled-Sobol smooth log-sum-exp L-BFGS-B initialization, the covariance matrix adaptation evolution strategy, and coordinate search, selected on a separate validation set, and evaluated on an independent holdout sample (\cref{tab:exp-mechanism-training}). For $\mathrm{U}_{2,2}$, we use the certified DSIC lower bound of \citet[Theorem~1]{sun2026randomizedmenumechanismtwobidder}, reported here as $0.8773$. For $\mathrm{B}^{1,2}_{2,2}$, the GemNet estimate of $0.5575$ \citep{wang2024gemnet} exceeds our AMA estimate and stays below our certified upper bound. For $\mathrm{DF}^{0.9}_{10,10}$, item-wise Myerson selling earns $8.1827$, exceeding the learned estimate ($8.1814$). Here item-wise Myerson uses reserve $1/2$ independently for each item. For the remaining asymmetric and dependent settings, holdout standard errors range from $0.00023$ to $0.00179$.

For $n$ uniform buyers and one item, integrating the positive part of the highest virtual value gives $\int_{1/2}^1(2s-1)ns^{n-1}\,\dd s=(n-1)/(n+1)+1/[(n+1)2^n]$ \citep{myerson1981optimal}. For one buyer and two independent uniform items on $[0,1]$, optimal revenue is $(12+2\sqrt{2})/27$ \citep{manelli2006bundling,pavlov2011optimal}.

For $A^{1/4,7/16}_{1,2}$, multiply both values by $16$ and put the wider interval first. On $[4,16]\times[4,7]$, the optimal menu of \citet{daskalakis2017strong} sells the second item and a half chance of the first for $8$, or both for $12$. The bundle sells for first value at least $8$, a region of area $24$. The lottery sells on a region of area $\int_4^8(7-8+s/2)\,\dd s=8$. Dividing by total area and rescaling gives $(12\cdot24+8\cdot8)/(36\cdot16)=11/18$.

For $\mathrm{DS}_{1,2}$, write $V=(st,s(1-t))$. The Jacobian $s$ gives conditional density $2s$ for the sum $s$ at every interior direction $t$. Along this ray, allocation $X(s)=t x_1(V)+(1-t)x_2(V)$ lies in $[0,1]$. Applying the two-sided IC argument of \cref{prop:general-threshold} to the ray gives $u(V)=\int_0^s X(a)\,\dd a$ after normalization. Integrating payment against $2s$ and exchanging integrals gives $\int_0^1(3s^2-1)X(s)\,\dd s\le\int_{1/\sqrt3}^1(3s^2-1)\,\dd s=2/(3\sqrt3)$. A bundle price of $1/\sqrt3$ attains the bound on every ray.

\input{Contents/Floats/tab_exp-mechanism-training.tex}

\subsection{Sampling experiments}
\Cref{tab:exp-finite-sample} reports upper confidence bounds from \cref{thm:finite-sample-rank} across four $3\times 10$ i.i.d.\ priors. With $2\times10^4$ and $2\times10^6$ buyer vectors, the mean excess over the matched known-prior bound is $0.95\%$ and $0.09\%$, respectively.

The known-prior and sample runs match in grid sizes, with different price grids and data-dependent rank intervals in the sample runs. Overhead compares two upper bounds and does not measure error relative to optimal revenue. Coverage is per setting and sample size. The plug-in column uses zero band radius and has no such coverage guarantee.

\input{Contents/Floats/tab_exp-finite-sample.tex}
\endgroup

%% file: Contents/Floats/tab_exp-runtime-metadata.tex
\begingroup
\begin{table}[htbp]
\caption{Grid configurations, solver modes, runtimes, and certified continuous upper bounds across all 39 primary benchmark settings. \emph{LP} denotes the COPT price-envelope LP (\emph{LP*} includes optional affine coupling IC), and \emph{Proj} denotes projected L-BFGS search. \emph{Solve} reports optimization time and \emph{Total} includes model construction and independent continuous certification. Across all 39 settings, median/mean solve time is $6.21$/$14.27$~s and median/mean total time is $8.23$/$19.03$~s. Certified upper bounds are rounded outward to six decimals.}
\label{tab:exp-runtime-metadata}
\centering\scriptsize\renewcommand{\arraystretch}{1.06}\setlength{\tabcolsep}{3.0pt}
\begin{tabular}{@{}llrrrr|llrrrr@{}}
\toprule
Setting & Mode & $L/Q/H$ & Solve & Total & Cert.\ $U$ & Setting & Mode & $L/Q/H$ & Solve & Total & Cert.\ $U$ \\
\midrule
$\mathrm{U}_{1,1}$ & LP & 12/10/1 & 0.00 & 0.67 & 0.250001 & $\mathrm{I}_{2,2}$ & LP* & 32/6/48 & 20.47 & 23.60 & 0.485341 \\
$\mathrm{U}_{3,1}$ & LP & 12/8/128 & 0.02 & 0.72 & 0.531279 & $\mathrm{I}_{3,5}$ & LP* & 10/5/28 & 69.23 & 77.76 & 1.820540 \\
$\mathrm{U}_{1,2}$ & LP & 48/10/1 & 0.50 & 0.76 & 0.549228 & $\mathrm{I}_{10,5}$ & Proj & 16/10/160 & 10.13 & 15.60 & 3.180258 \\
$\mathrm{U}_{1,5}$ & LP & 16/6/1 & 116.23 & 123.42 & 1.577468 & $\mathrm{I}_{3,10}$ & Proj & 9/9/144 & 28.41 & 53.15 & 3.922559 \\
$\mathrm{U}_{1,10}$ & Proj & 9/7/1 & 35.17 & 47.09 & 3.484735 & $A^{0,0.5}_{2,2}$ & LP & 32/6/16 & 2.66 & 3.98 & 0.664719 \\
$\mathrm{U}_{2,2}$ & Proj & 72/4/160 & 1.57 & 1.96 & 0.893912 & $A^{0,0.5}_{3,5}$ & LP & 4/7/16 & 6.21 & 7.25 & 2.250467 \\
$\mathrm{U}_{3,2}$ & Proj & 72/4/160 & 0.74 & 0.99 & 1.119257 & $A^{0,0.5}_{10,5}$ & LP & 4/6/40 & 9.24 & 11.40 & 3.145882 \\
$\mathrm{U}_{3,5}$ & Proj & 17/10/160 & 12.25 & 17.57 & 2.997525 & $A^{1/4,7/16}_{1,2}$ & LP & 32/6/1 & 0.35 & 0.46 & 0.611199 \\
$\mathrm{U}_{10,5}$ & Proj & 14/16/160 & 5.95 & 8.23 & 4.183220 & $A^{1/4,7/16}_{2,2}$ & LP & 32/6/16 & 2.93 & 3.98 & 0.866585 \\
$\mathrm{U}_{3,10}$ & Proj & 9/9/144 & 43.32 & 62.49 & 6.280191 & $A^{1/4,7/16}_{3,5}$ & LP & 4/7/16 & 5.80 & 6.82 & 2.646112 \\
$\mathrm{U}_{10,10}$ & Proj & 7/12/128 & 6.70 & 10.18 & 8.470785 & $A^{1/4,7/16}_{10,5}$ & LP & 4/6/40 & 9.45 & 11.24 & 3.213357 \\
$\mathrm{B}^{1,2}_{2,2}$ & Proj & 72/4/160 & 0.61 & 0.88 & 0.559767 & $\mathrm{DS}_{1,2}$ & LP & 33/4/1 & 0.05 & 0.09 & 0.384988 \\
$\mathrm{B}^{1,2}_{3,2}$ & Proj & 72/4/160 & 0.72 & 0.99 & 0.723140 & $\mathrm{DS}_{2,2}$ & LP & 33/4/12 & 0.68 & 0.98 & 0.627462 \\
$\mathrm{B}^{1,2}_{3,5}$ & Proj & 16/12/160 & 7.04 & 11.85 & 1.975906 & $\mathrm{DS}_{3,5}$ & LP & 14/4/12 & 1.93 & 2.41 & 1.131039 \\
$\mathrm{B}^{1,2}_{10,5}$ & Proj & 18/12/192 & 17.81 & 27.27 & 3.089760 & $\mathrm{DS}_{10,10}$ & LP & 13/4/12 & 1.46 & 2.00 & 2.125357 \\
$\mathrm{B}^{1,2}_{3,10}$ & Proj & 9/9/144 & 36.48 & 59.87 & 4.204032 & $\mathrm{DF}^{0.5}_{3,5}$ & Proj & 13/12/128 & 6.77 & 8.66 & 2.843694 \\
$\mathrm{B}^{0.5,0.5}_{2,2}$ & Proj & 72/4/160 & 0.72 & 0.99 & 0.934823 & $\mathrm{DF}^{0.5}_{10,10}$ & Proj & 7/12/128 & 13.45 & 18.13 & 8.354790 \\
$\mathrm{B}^{0.5,0.5}_{3,5}$ & Proj & 18/14/192 & 20.25 & 29.28 & 3.179365 & $\mathrm{DF}^{0.9}_{3,5}$ & Proj & 13/12/128 & 5.80 & 7.59 & 2.696490 \\
$\mathrm{B}^{0.5,0.5}_{10,5}$ & Proj & 12/12/128 & 4.15 & 5.68 & 4.570917 & $\mathrm{DF}^{0.9}_{10,10}$ & Proj & 7/12/128 & 11.35 & 15.52 & 8.223483 \\
$\mathrm{B}^{0.5,0.5}_{3,10}$ & Proj & 9/9/144 & 39.80 & 60.50 & 6.667170 & \multicolumn{6}{c}{{\it Times in seconds (39 primary settings)}} \\
\bottomrule
\end{tabular}
\end{table}
\endgroup

%% file: Contents/Floats/tab_exp-ds-diagnostics.tex
\begingroup
\begin{table}[htbp]
\caption{Upper bounds for two simplex instances. Intercept refinement increases subdivisions from 2 to 8 and price tiers from 12 to 96. Each row reports a separate continuous certificate.}
\label{tab:exp-ds-diagnostics}
\centering\small\renewcommand{\arraystretch}{1.1}
\begin{tabular}{@{}llr@{}}
\toprule
Setting & Configuration & Certified Upper\\
\midrule
$\mathrm{DS}_{3,5}$ & Baseline ($L=14$, 12 price tiers) & 1.131039\\
$\mathrm{DS}_{3,5}$ & Refined coarse grid ($L=20$) & 1.127564\\
$\mathrm{DS}_{3,5}$ & Refined intercept (8) \& prices (96) & 1.125656\\
\midrule
$\mathrm{DS}_{10,10}$ & Baseline ($L=13$, 12 price tiers) & 2.125357\\
$\mathrm{DS}_{10,10}$ & Refined coarse grid ($L=17$) & 2.112582\\
$\mathrm{DS}_{10,10}$ & Refined intercept (8) \& prices (96) & 2.102460\\
\bottomrule
\end{tabular}
\end{table}
\endgroup

%% file: Contents/Floats/tab_exp-mechanism-training.tex
\begingroup
\begin{table}[htbp]
\caption{Selected DSIC mechanism training configurations and holdout standard errors (SE) on the i.i.d.\ settings. Analytic rows use exact formulas; for $\mathrm{U}_{1,2}$ the exact optimal menu replaces the learned candidate.}
\label{tab:exp-mechanism-training}
\centering\small\renewcommand{\arraystretch}{1.1}
\begin{tabular}{@{}lrrrrrr@{}}
\toprule
Setting & Class & Train $N$ & Seed & Search (s) & Test $N$ & SE\\
\midrule
$\mathrm{U}_{2,2}$ & AMA & 65536 & 601 & 120 & 4194304 & 0.000181\\
$\mathrm{U}_{3,2}$ & AMA & 65536 & 601 & 120 & 1048576 & 0.000330\\
$\mathrm{B}^{1,2}_{2,2}$ & AMA & 65536 & 601 & 120 & 1048576 & 0.000276\\
$\mathrm{B}^{1,2}_{3,2}$ & AMA & 65536 & 601 & 120 & 1048576 & 0.000261\\
$\mathrm{U}_{3,5}$ & AMA & 524288 & 197 & 3600 & 262144 & 0.001066\\
$\mathrm{U}_{1,1}$ & AMA & 65536 & 601 & 120 & analytic & --\\
$\mathrm{U}_{1,2}$ & AMA & 65536 & 601 & 120 & analytic & --\\
$\mathrm{U}_{1,5}$ & AMA & 16384 & 601 & 180 & 262144 & 0.001404\\
$\mathrm{U}_{3,1}$ & AMA & 65536 & 601 & 120 & analytic & --\\
$\mathrm{U}_{3,10}$ & VVCA & 16384 & 41 & 900 & 65536 & 0.003019\\
$\mathrm{U}_{10,5}$ & AMA & 65536 & 511 & 900 & 262144 & 0.000487\\
$\mathrm{U}_{10,10}$ & VVCA & 4096 & 41 & 180 & 16384 & 0.002757\\
$\mathrm{B}^{1,2}_{3,5}$ & AMA & 16384 & 601 & 180 & 262144 & 0.000895\\
$\mathrm{B}^{1,2}_{10,5}$ & AMA & 4096 & 41 & 180 & 262144 & 0.000598\\
$\mathrm{B}^{1,2}_{3,10}$ & VVCA & 4096 & 41 & 180 & 65536 & 0.002685\\
$\mathrm{B}^{0.5,0.5}_{2,2}$ & AMA & 65536 & 601 & 120 & 1048576 & 0.000466\\
$\mathrm{B}^{0.5,0.5}_{3,5}$ & AMA & 16384 & 601 & 180 & 262144 & 0.001303\\
$\mathrm{B}^{0.5,0.5}_{10,5}$ & AMA & 4096 & 41 & 180 & 262144 & 0.000489\\
$\mathrm{B}^{0.5,0.5}_{3,10}$ & VVCA & 4096 & 41 & 180 & 65536 & 0.003824\\
$\mathrm{I}_{2,2}$ & AMA & 65536 & 601 & 120 & 1048576 & 0.000259\\
$\mathrm{I}_{3,5}$ & AMA & 16384 & 601 & 180 & 262144 & 0.001034\\
$\mathrm{I}_{10,5}$ & AMA & 16384 & 601 & 180 & 262144 & 0.000870\\
$\mathrm{I}_{3,10}$ & VVCA & 4096 & 41 & 180 & 65536 & 0.003076\\
\bottomrule
\end{tabular}
\end{table}
\endgroup

%% file: Contents/Floats/tab_exp-finite-sample.tex
\begingroup
\begin{table}[htbp]
\caption{Finite-sample $95\%$ confidence upper bounds (\cref{thm:finite-sample-rank}) on four $3\times 10$ i.i.d.\ priors using $B$ buyer samples ($L/Q/H=4/12/16$, 4096 histogram bins, seed 50). Overhead measures $100\ln(U_{\mathrm{conf}}/U_{\mathrm{known}})$ relative to the matched known-distribution dual bound.}
\label{tab:exp-finite-sample}
\centering\small\renewcommand{\arraystretch}{1.1}
\begin{tabular}{@{}lrrrrr@{}}
\toprule
Prior & Samples $B$ & Known-prior $U$ & Plugin envelope & $95\%$ Conf.\ $U$ & Overhead (\%)\\
\midrule
$\mathrm{U}_{3,10}$ & $2\times 10^4$ & 6.306330 & 6.314454 & 6.351245 & +0.71\\
$\mathrm{B}^{1,2}_{3,10}$ & $2\times 10^4$ & 4.231747 & 4.237997 & 4.281973 & +1.18\\
$\mathrm{B}^{0.5,0.5}_{3,10}$ & $2\times 10^4$ & 6.695297 & 6.703317 & 6.740786 & +0.68\\
$\mathrm{I}_{3,10}$ & $2\times 10^4$ & 3.945355 & 3.947461 & 3.994832 & +1.25\\
\midrule
$\mathrm{U}_{3,10}$ & $2\times 10^6$ & 6.306330 & 6.308871 & 6.312527 & +0.10\\
$\mathrm{B}^{1,2}_{3,10}$ & $2\times 10^6$ & 4.231747 & 4.233046 & 4.237494 & +0.14\\
$\mathrm{B}^{0.5,0.5}_{3,10}$ & $2\times 10^6$ & 6.695297 & 6.696565 & 6.700293 & +0.07\\
$\mathrm{I}_{3,10}$ & $2\times 10^6$ & 3.945355 & 3.942363 & 3.947069 & +0.04\\
\bottomrule
\end{tabular}
\end{table}
\endgroup

%% file: Contents/Components/D_ImplementationDetails.tex
\begingroup
\section{Implementation Details}
\label[appendix]{app:implementation}

\subsection{Marginal CDFs and partial moments}
Evaluating \eqref{eq:product-phi} requires the cumulative distribution function $F(t)=\Pr(V_j\le t)$ of the item under consideration (using $F$ locally for its marginal) and first partial moment $M_1(t)=\int_0^t s\,\dd F(s)$. For the atomless marginals below, any coarse interval $I=[\ell,r]$ of probability $p=F(r)-F(\ell)>0$ and any threshold $\theta\in[\ell,r]$ satisfy
\[
\begin{aligned}
\bbE[(V_j-\lambda)\one\{V_j\ge\theta\}]&=M_1(1)-M_1(\theta)-\lambda(1-F(\theta)),\\
\bbE[(V_j-\theta)_+\mid V_j\in I]&=\frac{M_1(r)-M_1(\theta)-\theta(F(r)-F(\theta))}{p}.
\end{aligned}
\]
The tested marginals admit closed-form expressions:
\begin{itemize}
\item \textbf{Uniform on $[a,b]$:} Set $s=\min(b,\max(a,t))$. Then $F(t)=(s-a)/(b-a)$ and $M_1(t)=(s^2-a^2)/(2(b-a))$.
\item \textbf{$\mathrm{Beta}(\alpha,\beta)$:} $F(t)=I_t(\alpha,\beta)$ and $M_1(t)=\frac{\alpha}{\alpha+\beta}I_t(\alpha+1,\beta)$, where $I_t$ is the regularized incomplete beta function.
\item \textbf{Irregular mixture ($\mathrm{I}$):} With density $2$ on $[0,3/8]$ and $2/5$ on $(3/8,1]$, $F(t)=2\min(t,3/8)+\frac{2}{5}(t-3/8)_+$ and $M_1(t)=\min(t,3/8)^2+\frac{1}{5}(t^2-(3/8)^2)_+$.
\end{itemize}

\subsection{Continuous certification, projected search, and optional affine IC}

\paragraph{Independent items with unequal supports.}
The rectangular benchmarks use separate prices and supports $[a,b_j]$. Anchor the utility integral at $a$ on item $j$. Integrating the allocation from $a$ to $s$ replaces each threshold $\theta$ by $\max(a,\theta)$ in the excess term and replaces $u(0,z)$ by $u(a,z)\in[0,m]$. There is no atom at $a$, and the empty tail is available at $b_j$. Thus the same boundary allowance suffices even if the fitted conditional share is negative. For fixed $j,r,h$, write $A(s)$ for the piecewise constant share and define
\[
 J(c,\theta)=\int_\theta^c [s-\lambda_{j,h}-A(s)(s-\theta)]\,\dd s,\qquad a\le\theta\le c\le b_j .
\]
The conditional payoff is $J(b_j,\theta)/(b_j-a)$. In each open share interval, $\partial_\theta J=\lambda_{j,h}-\theta+\int_\theta^c A(s)\,\dd s$ and $\partial_{\theta\theta}J=-1-A(\theta)$. The verifier compares both endpoints and any isolated interior maximum of each polynomial piece using rational arithmetic.

\paragraph{A uniform error bound between verification knots.}
For the i.i.d.\ cases, let $Y(\theta)$ denote the expression inside the supremum in \eqref{eq:product-phi}. Write $a_i=a_{(i,r),j}$ and $p_i=\Pr(S\in I_{j,i})$. Take adjacent verification knots $a<b$ inside the closure of interval $i$, splitting also at $3/8$ for the irregular law. Put $\Delta v=b-a$, $\Delta p=F(b)-F(a)>0$, and $\gamma=(F(\theta)-F(a))/\Delta p$. Let $e$ bound $|\theta-(1-\gamma)a-\gamma b|$ on $[a,b]$. Then
\begin{equation}
 Y(\theta)\le\max\{Y(a),Y(b)\}+
 \left(w_{jr}+\frac{|a_i|}{p_i}\right)\frac{\Delta v\,\Delta p}{4}
 +\left(|a_i|+\left|\sum_{k>i}a_k\right|\right)e .
 \label{eq:interval-allowance}
\end{equation}
Indeed, an absolutely continuous function on $[l,r]$ whose derivative lies almost everywhere in a range of width $D$ differs from its chord at $s$ by at most $D(s-l)(r-s)/(r-l)\le D(r-l)/4$. Subtracting the chord gives the difference of the two secant slopes times $(s-l)(r-s)/(r-l)$. In probability coordinates $p=F(\theta)$, the price term is affine and the tail first moment $\int_p^1 F^{-1}(q)\,\dd q$ has derivative range of width $\Delta v$. In value coordinates the conditional excess in bin $i$ has derivative $-\Pr(S>\theta\mid S\in I_{j,i})$, of magnitude at most one and range of width $\Delta p/p_i$. Changing its chord to probability coordinates costs at most $e$. Lower bins contribute zero. The excesses in higher bins all have slope $-1$, so their coefficients combine before taking the absolute value. This proves \eqref{eq:interval-allowance}.

On constant-density segments $e=0$. For $\mathrm{B}^{1,2}$, substitution of $F(\theta)=2\theta-\theta^2$ gives absolute deviation $(\theta-a)(b-\theta)/(2-a-b)$, hence $e=\Delta v^2/[4(2-a-b)]$ suffices. For $\mathrm{B}^{0.5,0.5}$, the inverse CDF $\sin^2(\pi p/2)$ has second derivative bounded in magnitude by $\pi^2/2<5$. Subtracting the chord and comparing with the two quadratics $\pm 5(p-F(a))(F(b)-p)/2$ gives $e=5\Delta p^2/8$.

\paragraph{Outward rounding.}
The interval verifier uses Arb enclosures and adds each interval allowance to both endpoints, taking the larger allowance at shared knots. Each resulting upper estimate has the form $d-\lambda t$ with nonnegative weighted tail mass $t$. Rounding $d$ up and $t$ down to multiples of $2^{-46}$, and rounding the price down to a multiple of $2^{-40}$ only in this subtraction, can only increase the estimate. An integer upper hull evaluates the maximum of these affine functions. Supply costs use the repaired prices themselves with upward enclosures of $G_n$. In rational calculations the power in $G_n$ for $n\ge2$ can be bounded by raising a proposed upper endpoint to the power $n-1$ and comparing it with $t_h^n$. After including the residual terms of \eqref{eq:cert-upper} and multiplying by $n$, we round up to a multiple of $10^{-12}$.

\paragraph{Projected search.}
For larger symmetric problems we also fit candidates by L-BFGS. The search rescales shares using $\sqrt{w_{jr}p_i}$, projects onto cell conservation by subtracting weighted means of deviations, and targets nonnegative line sums using normalized squares. Concave hulls of tail payoffs give priority scores. A priority above a fraction $z$ of other types wins against $n-1$ independent opponents with probability $z^{n-1}$ in the absence of ties. These search approximations affect the candidate only. The verifier recomputes the bound from its prices and shares.

\paragraph{Affine transport IC.}
For locally uniform product cells, coordinatewise rescaling sends the conditional law on a source cell $A$ to that on a target $B$. Write $U_A=\bbE[u(V)\mid V\in A]$. BIC allows us to add the following nonnegative quantity to the per-buyer revenue for each map $T$ and multiplier $\beta_{AB}\ge0$:
\[
 \beta_{AB}\big\{U_B-U_A-\bbE[(T(V)-V)\cdot x(V)\mid V\in A]\big\}.
\]
Collecting coefficients of $-U_C$ replaces the target mass $w_C$ in the conservation constraint and in $\delta_C$ by $w_C+\sum_B\beta_{CB}-\sum_A\beta_{AC}$. In the weighted envelope for the source cell, subtract $\beta_{AB}\bbE[(T_j(V)-V_j)\one\{V_j>\theta\}\mid V\in A]$ for each outgoing map. If $T_j(V)-V_j=d_{AB}+c_{AB}V_j$, the constant part is affine in tail probability. The tail first moment argument above adds at most $|\sum_B\beta_{AB}c_{AB}|\Delta v\,\Delta p/(4p_i)$ to \eqref{eq:interval-allowance} in the source bin $i$. The remaining boundary allowance is unchanged. We use this option on breakpoint-aligned irregular grids. The argument requires nonnegative multipliers at verification. The target weights can have either sign. The proof of \cref{thm:continuous-certification} still applies because each utility is between zero and $m$.

\subsection{Handling structured correlated benchmark distributions}

\paragraph{Uniform simplex.}
For $\mathrm{DS}_{n,m}$, let $b(z)=1-\sum_{k\ne j}z_k$. Integrating the joint density $m!$ along coordinate $j$ gives transverse density $m!b(z)$ on $b(z)>0$ and conditional law $U[0,b(z)]$. We fit separate envelope values at sampled intercepts. For verification define $M(c)=\max_{0\le\theta\le c}J(c,\theta)$ and $N(c)=(-\int_0^c A(s)\,\dd s)_+$ on each transverse cell, now with lower endpoint zero. The conditional normalization cancels against the transverse density. For $D_r=C_{-j,r}\cap\{z:b(z)>0\}$ this gives
\[
 w_{jr}\bbE_{jr}[\Phi_{jh}(V_{-j})]=m!\int_{D_r}M(b(z))\,\dd z,
 \qquad \eta_{jr}=m!\int_{D_r}N(b(z))\,\dd z .
\]
At each intercept knot we maximize over the entire threshold interval by the quadratic calculation above. Between knots in one share interval, \cref{lem:simplex-curvature} bounds $M$ by a chord plus a constant, and $N$ is convex as the maximum of zero and an affine function. Thus we need only volumes and first moments of the intercept.

For a box with coordinate lower endpoints $k_i/L$, write $z_i=(k_i+s_i)/L$ and $d=m-1$. Under normalized Lebesgue measure on the full box the $s_i$ are independent uniforms on $[0,1]$. The volume factor is $L^{-d}$ and $b=(L-\sum_i k_i-S)/L$ for $S=\sum_i s_i$. Excluding $s_i>1$ by inclusion--exclusion from the nonnegative simplex of volume $(x)_+^d/d!$ gives
\[
 P(x)=\Pr(S\le x)=\frac1{d!}\sum_{q=0}^{d}(-1)^q\binom dq(x-q)_+^d,
 \qquad \bbE[S\one\{S\le x\}]=xP(x)-\int_{-\infty}^x P(t)\,\dd t .
\]
The second identity follows by integration by parts. Differences at the transformed endpoints integrate each chord exactly, restricting to $b>0$.

\paragraph{Fr\'echet mixture.}
For $\mathrm{DF}^{\rho}_{n,m}$, symmetrize over item labels and apply \eqref{eq:border-price} to the full mixture with common prices. On the diagonal all interim item allocations for a buyer equal $X(s)$ at $s\mathbf 1$. Set $g(s)=u(s\mathbf 1)/m$. Applying BIC to two diagonal reports and dividing by $m$ gives
\[
 (b-a)X(a)\le g(b)-g(a)\le(b-a)X(b),\qquad 0\le a<b\le1 .
\]
Thus $g(0)=0$ and $g(s)=\int_0^s X(t)\,\dd t$. The diagonal payoff per item and tier is bounded by $\max_{\theta\in[0,1]}(\theta-\lambda_h)(1-\theta)=(1-\lambda_h)_+^2/4$, attained at $\min\{1,(1+\lambda_h)/2\}$ in this scalar maximization. Let $R_{\rm cube}$ denote the right side of \eqref{eq:cert-upper} excluding supply costs, computed under the independent cube law. The resulting bound is
\[
 \frac{\OPT^{\mathrm{BIC}}}{n}\le \sum_j C_j(\lambda_j)+(1-\rho)R_{\rm cube}
       +\rho m\sum_h\Delta_h(1-\lambda_h)_+^2/4 .
\]
The priced diagonal contribution of all items is $m$ times the scalar expression for $(X,g)$. Integrating the threshold identity against the uniform diagonal value gives $(\theta-\lambda_h)(1-\theta)$ per layer. The shared prices charge supply once. We may drop the IC constraints between components because each component bounds the contribution of the same original mechanism. The following lemmas justify the interpolation step and quantify the loss from using coordinate lines alone on a diagonal.

\input{Contents/Statements/lem_simplex-curvature.tex}
\input{Contents/Proofs/prf_lem_simplex-curvature.tex}

\input{Contents/Statements/lem_perfect-correlation-gap.tex}
\input{Contents/Proofs/prf_lem_perfect-correlation-gap.tex}
\endgroup

%% file: Contents/Statements/lem_simplex-curvature.tex
\begingroup
\begin{lemma}[Truncated-line curvature bound on the simplex]
\label{lem:simplex-curvature}
Fix a piecewise-constant utility share $\alpha_j(v)$ equal to $\alpha_j$ almost everywhere on an intercept subinterval $[\ell,r]\subseteq[0,1]$, and define for $b'\in[\ell,r]$ and $\theta\in[0,b']$ the net line contribution
\[
F(b',\theta)\ =\ \int_\theta^{b'}\big(v-\lambda-\alpha_j(v)(v-\theta)\big)\,\dd v.
\]
Then the supremum $M(b')=\sup_{\theta\in[0,b']} F(b',\theta)$ satisfies, for every $b'=(1-\eta)\ell+\eta r\in[\ell,r]$ with $\eta\in[0,1]$,
\[
M(b')\ \le\ (1-\eta)M(\ell)+\eta M(r)+\frac{(\alpha_j-1)_+(r-\ell)^2}{8}.
\]
\end{lemma}
\endgroup

%% file: Contents/Proofs/prf_lem_simplex-curvature.tex
\begingroup
\begin{proof}[Proof of \cref{lem:simplex-curvature}]
\label{prf:lem:simplex-curvature}
Recall that for any $C^2$ function $h$ on $[\ell,r]$ with $h''(b')\ge -C$ ($C\ge 0$), the function $h(b')+\frac{C}{2}(b'-\ell)(b'-r)$ is convex on $[\ell,r]$, so $h((1-\eta)\ell+\eta r)\le (1-\eta)h(\ell)+\eta h(r)+\frac{C}{2}\eta(1-\eta)(r-\ell)^2\le(1-\eta)h(\ell)+\eta h(r)+\frac{C}{8}(r-\ell)^2$.

We verify that $F(b',\theta)$ is bounded by a family of functions on $[\ell,r]$ whose second derivatives in $b'$ are all at least $-(\alpha_j-1)_+$.
\begin{enumerate}
\item If $\theta\le\ell$ is held fixed as $b'$ varies over $[\ell,r]$, differentiating $F(b',\theta)$ with respect to $b'$ gives $\partial_{b'}F(b',\theta)=b'-\lambda-\alpha_j(b'-\theta)$ and $\partial_{b'}^2 F(b',\theta)=1-\alpha_j\ge -(\alpha_j-1)_+$.
\item If $\theta\in(\ell,b']$, reparameterize $\theta=b'-\delta(b'-\ell)$ with fixed $\delta\in[0,1]$. Because $\alpha_j(v)=\alpha_j$ almost everywhere on $[\ell,r]$, integrating directly yields
\[
F\big(b',b'-\delta(b'-\ell)\big)\ =\ \delta(b'-\ell)\Big(b'-\lambda-\frac{1+\alpha_j}{2}\delta(b'-\ell)\Big).
\]
Differentiating twice with respect to $b'$ gives $2\delta-(1+\alpha_j)\delta^2$. For $\delta\in[0,1]$, this quadratic in $\delta$ is minimized at the endpoints $\delta\in\{0,1\}$ (when $\alpha_j\ge -1$) or nonnegative (when $\alpha_j<-1$), so $2\delta-(1+\alpha_j)\delta^2\ge\min(0,1-\alpha_j)=-(\alpha_j-1)_+$.
\end{enumerate}
Applying the quadratic-curvature inequality to every fixed $\theta\le\ell$ and every fixed $\delta\in[0,1]$, and taking the supremum over all choices, yields the claimed bound on $M(b')$.
\end{proof}
\endgroup

%% file: Contents/Statements/lem_perfect-correlation-gap.tex
\begingroup
\begin{lemma}[Coordinatewise relaxation under perfect correlation]
\label{lem:perfect-correlation-gap}
For $n=1$, $m=2$ and $V_1=V_2=T\sim U[0,1]$, $\OPT^{\mathrm{BIC}}=1/2$. The minimum of the right side of \eqref{eq:general-upper} over admissible shares and prices is $1$, attained at zero prices.
\end{lemma}
\endgroup

%% file: Contents/Proofs/prf_lem_perfect-correlation-gap.tex
\begingroup
\begin{proof}[Proof of \cref{lem:perfect-correlation-gap}]
\label{prf:lem:perfect-correlation-gap}
Write $y(t)=x_1(t,t)+x_2(t,t)$. Applying \eqref{eq:bic} along the diagonal and summing the two-sided slope bounds as in \cref{prop:general-threshold} gives $u(t,t)=u(0,0)+\int_0^t y(s)\,\dd s$. Fubini and $0\le y\le2$ bound revenue by
\[
\int_0^1(2t-1)y(t)\,\dd t-u(0,0)\le\int_{1/2}^1 2(2t-1)\,\dd t=1/2.
\]
A bundle price of $1$ attains this bound.

Given the other value $t$, the conditional law is a point mass at $t$. Conditional nonnegativity forces $\alpha_j(t,t)\ge0$ almost surely. The closed threshold $t$ incurs no utility cost, and the empty tail yields zero. No threshold can do better, so $\Phi_{jh}(t)=(t-\lambda_{j,h})_+$. As $G_1(s)=1-s$, the supply cost telescopes to $\sum_h\Delta_h\lambda_{j,h}$. Thus the coordinatewise bound equals
\[
\sum_{j,h}\Delta_h\,\bbE_{T\sim U[0,1]}[\max\{\lambda_{j,h},T\}]
\ge 2\bbE[T]=1.
\]
Zero prices attain equality. A positive price on any tier of positive width makes the inequality strict.
\end{proof}
\endgroup

%% file: Contents/Components/E_FiniteSampleGuarantees.tex
\begingroup
\section{Finite-Sample Guarantees}
\label[appendix]{app:finite-sample}

We now observe $B$ independent buyer vectors. All $Bm$ coordinates are i.i.d.\ with unknown common law $F_1$. The Dvoretzky--Kiefer--Wolfowitz inequality gives a simultaneous confidence band for its cumulative distribution function. We use this band to bound the threshold integrals in \cref{thm:general-price-bound}.

\input{Contents/Statements/thm_finite-sample-rank.tex}
\input{Contents/Proofs/prf_thm_finite-sample-rank.tex}
\endgroup

%% file: Contents/Statements/thm_finite-sample-rank.tex
\begingroup
\begin{theorem}[Finite-sample rank bound]
\label{thm:finite-sample-rank}
Let $N=Bm$ independent scalar observations have law $F_1$ on $[0,1]$, with empirical CDF $\widehat F$. For failure probability $0<\alpha<1$ (distinct from the indexed shares $\alpha_{\mathbf s,j}$), let $\varepsilon=\lceil\sqrt{N\ln(2/\alpha)/2}\rceil/N$ and $[l(x),b(x)]=[\widehat F(x)-\varepsilon,\widehat F(x)+\varepsilon]\cap[0,1]$, with $l(0^-)=0$. Represent values by independent uniform ranks. Choose rank intervals $(s_{i-1},s_i]$ with $0=s_0<\cdots<s_L=1$, masses $p_i=s_i-s_{i-1}$, and item-symmetric shares $\alpha_{\mathbf s,j}$ constant on rank cells. For a fixed item, let $r$ denote the other rank indices, $w_r$ their joint mass and $a_{ri}=w_r p_i\alpha_{(i,r),j}$. Use labeled cells in the sums below. Define
\[
 H_r(u)=w_r(1-u)-\sum_i a_{ri}\min\{1,\max\{0,(s_i-u)/p_i\}\}.
\]
Use $0=\lambda_{-1}\le\lambda_0\le\cdots\le\lambda_{H-1}$ on the allocation tiers of \cref{sec:general-dual}. Let $\overline\Phi_{rh}$ bound
\[
\sup_{\substack{0\le\theta\le1\\ l(\theta^-)\le z\le b(\theta)}}
\left[w_r(\theta-\lambda_h)(1-z)+
 \int_\theta^1\sup_{l(x)\le u\le b(x)}H_r(u)\,\dd x\right].
\]
With probability at least $1-\alpha$, simultaneously for these choices, including data-dependent ones,
\[
\begin{aligned}
\frac{\OPT^{\mathrm{BIC}}(n,m,F_1^{\otimes m})}{nm}
&\le \sum_h(\lambda_h-\lambda_{h-1})G_n(t_h)+\sum_{r,h}\Delta_h\overline\Phi_{rh}\\
&\quad+\sum_{\mathbf s}w_{\mathbf s}\Big(\sum_j\alpha_{\mathbf s,j}-1\Big)_+
+m\sum_r\Big(-\sum_i a_{ri}\Big)_+ ,
\end{aligned}
\]
where $w_{\mathbf s}$ is the product of the rank interval masses. Both corrections vanish for shares satisfying \eqref{eq:finite-price-lp}'s conservation and line constraints on ranks.
\end{theorem}
\endgroup

%% file: Contents/Proofs/prf_thm_finite-sample-rank.tex
\begingroup
\begin{proof}[Proof of \cref{thm:finite-sample-rank}]
\label{prf:thm:finite-sample-rank}
By the Dvoretzky--Kiefer--Wolfowitz inequality with the sharp constant \citep{massart1990tight}, the event $l(x)\le F_1(x)\le b(x)$ for every $x$ has probability at least $1-2\exp(-2N\varepsilon^2)\ge1-\alpha$. Work on this event. Let $P_1,\ldots,P_m$ be fresh independent uniform ranks and set $V_j=F_1^{-1}(P_j)$ using the generalized inverse $F_1^{-1}(p)=\inf\{x\in[0,1]:F_1(x)\ge p\}$. Condition on the other ranks. The mechanism still takes values as reports. The utility split and its residual bound hold pointwise on the enlarged space, so shares can depend on ranks even when several ranks give the same value. Apply the coordinatewise decomposition in \emph{value} space. The boundary coefficient on rank cell $r$ is $\sum_i a_{ri}/w_r$. By item symmetry of the parameters, dividing the two residuals in \eqref{eq:cert-upper} by $m$ gives the corrections in the claim.

For threshold $\theta$, the closed and open tails correspond almost surely to $P_j>z$ with $z=F_1(\theta^-)$ and $z=F_1(\theta)$ respectively. Write $I_i=(s_{i-1},s_i]$. The weighted line contribution is
\begin{align*}
 &w_r\bbE[(V_j-\lambda_h)\one\{P_j>z\}]
 -\sum_i a_{ri}\bbE[(V_j-\theta)_+\mid P_j\in I_i]\\
 &\qquad=w_r(\theta-\lambda_h)(1-z)+\int_\theta^1 H_r(F_1(x))\,\dd x .
\end{align*}
Indeed $(V_j-\theta)_+=\int_\theta^1\one\{P_j>F_1(x)\}\,\dd x$ almost surely, and the fraction of $I_i$ above $u$ is the clipped fraction in $H_r$. The band contains $F_1(x)$ and covers both choices of $z$ by left limits. The stated supremum thus bounds each contribution. Summing the tiers and transverse cells and adding the common supply cost proves the claim. The event involves only the CDF and hence covers all fitted parameters.

For binned observations we widen the band on each bucket using the counts before and through that bucket. The extreme cutoffs are included on both sides of each bucket when maximizing, with the bucket containing a boundary observation used for its atom. On each band $H_r$ is piecewise affine, so checking endpoints and contained rank knots suffices. After replacing the integrand by these bucket bounds the expression is separately affine in $\theta$ and $z$ on each bucket rectangle. Its maximum occurs at a corner. All arithmetic for these comparisons can be performed with integers and rational bounds.
\end{proof}
\endgroup

%% file: reference.bib
@article{myerson1981optimal, title={Optimal Auction Design}, volume={6}, ISSN={1526-5471}, url={http://dx.doi.org/10.1287/moor.6.1.58}, DOI={10.1287/moor.6.1.58}, number={1}, journal={Mathematics of Operations Research}, publisher={Institute for Operations Research and the Management Sciences (INFORMS)}, author={Myerson, Roger B.}, year={1981}, month=Feb, pages={58--73} }

@article{daskalakis2017strong, title={Strong Duality for a Multiple-Good Monopolist}, volume={85}, ISSN={0012-9682}, url={http://dx.doi.org/10.3982/ecta12618}, DOI={10.3982/ecta12618}, number={3}, journal={Econometrica}, publisher={The Econometric Society}, author={Daskalakis, Constantinos and Deckelbaum, Alan and Tzamos, Christos}, year={2017}, pages={735--767} }

@misc{conitzer2002complexity,
      title={Complexity of Mechanism Design},
      author={Vincent Conitzer and Tuomas Sandholm},
      year={2002},
      howpublished={arXiv preprint arXiv:cs/0205075},
      eprint={cs/0205075},
      archivePrefix={arXiv},
      primaryClass={cs.GT},
      url={https://arxiv.org/abs/cs/0205075},
}

@article{dutting2024optimal, title={Optimal Auctions through Deep Learning: Advances in Differentiable Economics}, volume={71}, ISSN={1557-735X}, url={http://dx.doi.org/10.1145/3630749}, DOI={10.1145/3630749}, number={1}, journal={Journal of the ACM}, publisher={Association for Computing Machinery (ACM)}, author={Dütting, Paul and Feng, Zhe and Narasimhan, Harikrishna and Parkes, David C. and Ravindranath, Sai Srivatsa}, year={2024}, month=Feb, pages={1--53} }

@inproceedings{wang2024gemnet, series={EC ’24}, title={GemNet: Menu-Based, Strategy-Proof Multi-Bidder Auctions Through Deep Learning}, url={http://dx.doi.org/10.1145/3670865.3673454}, DOI={10.1145/3670865.3673454}, booktitle={Proceedings of the 25th ACM Conference on Economics and Computation}, publisher={ACM}, author={Wang, Tonghan and Jiang, Yanchen and Parkes, David C.}, year={2024}, month=jul, pages={1100--1100}, collection={EC ’24} }

@misc{jiang2026duality,
      title={Duality for Optimal Multi-Item, Multi-Bidder Auction Design: Revenue Certificates through Deep Learning},
      author={Yanchen Jiang and David C. Parkes and Tonghan Wang},
      year={2026},
      howpublished={arXiv preprint arXiv:2606.10112},
      eprint={2606.10112},
      archivePrefix={arXiv},
      primaryClass={cs.GT},
      url={https://arxiv.org/abs/2606.10112},
}

@article{manelli2006bundling, title={Bundling as an optimal selling mechanism for a multiple-good monopolist}, volume={127}, ISSN={0022-0531}, url={http://dx.doi.org/10.1016/j.jet.2005.08.007}, DOI={10.1016/j.jet.2005.08.007}, number={1}, journal={Journal of Economic Theory}, publisher={Elsevier BV}, author={Manelli, Alejandro M. and Vincent, Daniel R.}, year={2006}, month=Mar, pages={1--35} }

@article{pavlov2011optimal, title={Optimal Mechanism for Selling Two Goods}, volume={11}, ISSN={2194-6124}, url={http://dx.doi.org/10.2202/1935-1704.1664}, DOI={10.2202/1935-1704.1664}, number={1}, journal={The B.E. Journal of Theoretical Economics}, publisher={Walter de Gruyter GmbH}, author={Pavlov, Gregory}, year={2011}, month=Feb }

@inproceedings{yao2017dominant, series={EC ’17}, title={Dominant-Strategy versus {Bayesian} Multi-item Auctions: Maximum Revenue Determination and Comparison}, url={http://dx.doi.org/10.1145/3033274.3085120}, DOI={10.1145/3033274.3085120}, booktitle={Proceedings of the 2017 ACM Conference on Economics and Computation}, publisher={ACM}, author={Yao, Andrew Chi-Chih}, year={2017}, month=Jun, pages={3--20}, collection={EC ’17} }

@article{giannakopoulos2018duality, title={Duality and Optimality of Auctions for Uniform Distributions}, volume={47}, ISSN={1095-7111}, url={http://dx.doi.org/10.1137/16m1072218}, DOI={10.1137/16m1072218}, number={1}, journal={SIAM Journal on Computing}, publisher={Society for Industrial \& Applied Mathematics (SIAM)}, author={Giannakopoulos, Yiannis and Koutsoupias, Elias}, year={2018}, month=Jan, pages={121--165} }

@inproceedings{sandholm2003automated, title={Automated Mechanism Design: A New Application Area for Search Algorithms}, ISBN={9783540451938}, ISSN={1611-3349}, url={http://dx.doi.org/10.1007/978-3-540-45193-8_2}, DOI={10.1007/978-3-540-45193-8_2}, booktitle={Principles and Practice of Constraint Programming -- CP 2003}, publisher={Springer Berlin Heidelberg}, author={Sandholm, Tuomas}, year={2003}, pages={19--36} }

@article{sandholm2015automated, title={Automated Design of Revenue-Maximizing Combinatorial Auctions}, volume={63}, ISSN={1526-5463}, url={http://dx.doi.org/10.1287/opre.2015.1398}, DOI={10.1287/opre.2015.1398}, number={5}, journal={Operations Research}, publisher={Institute for Operations Research and the Management Sciences (INFORMS)}, author={Sandholm, Tuomas and Likhodedov, Anton}, year={2015}, month=Oct, pages={1000--1025} }

@inproceedings{shen2019automated,
title = {Automated mechanism design via neural networks},
author = {Weiran Shen and Pingzhong Tang and Song Zuo},
year = {2019},
URL = {https://arxiv.org/pdf/1805.03382.pdf},
booktitle = {Proceedings of the 18th International Conference on Autonomous Agents and MultiAgent Systems},
pages = {215--223}
}

@inproceedings{curry2023differentiable, series={IJCAI-2023}, title={Differentiable Economics for Randomized Affine Maximizer Auctions}, url={http://dx.doi.org/10.24963/ijcai.2023/293}, DOI={10.24963/ijcai.2023/293}, booktitle={Proceedings of the Thirty-Second International Joint Conference on Artificial Intelligence}, publisher={International Joint Conferences on Artificial Intelligence Organization}, author={Curry, Michael and Sandholm, Tuomas and Dickerson, John}, year={2023}, month=Aug, pages={2633--2641}, collection={IJCAI-2023} }

@misc{kolesnikov2022beckmann,
      title={Beckmann's approach to multi-item multi-bidder auctions},
      author={Alexander V. Kolesnikov and Fedor Sandomirskiy and Aleh Tsyvinski and Alexander P. Zimin},
      year={2022},
      howpublished={arXiv preprint arXiv:2203.06837},
      eprint={2203.06837},
      archivePrefix={arXiv},
      primaryClass={econ.TH},
      url={https://arxiv.org/abs/2203.06837},
}

@misc{yin2026optimalmultiitemauctionscost,
      title={Optimal Multi-Item Auctions and the Cost of Dominant Strategies},
      author={Zihang Yin},
      year={2026},
      howpublished={arXiv preprint arXiv:2612.20462},
      eprint={2612.20462},
      archivePrefix={arXiv},
      primaryClass={econ.TH},
      url={https://arxiv.org/abs/2612.20462},
}

@misc{atashbar2026bayesian,
  title={Bayesian auctions earn strictly more than dominant-strategy auctions for two bidders and two uniform items: a certified gap},
  author={Tohid Atashbar},
  howpublished={Hexagon preprint hexagon:2612.04407v1},
  year={2026},
  url={https://hexagonmath.org/2612.04407v1}
}

@misc{atashbar2026dsic,
  title={A Revenue-Optimal {DSIC} Auction for Two Bidders and Two Items with Independent Uniform Values: An Exact Limit Construction and Certified Revenue Bounds},
  author={Tohid Atashbar},
  howpublished={Hexagon preprint hexagon:2612.04693v3},
  year={2026},
  url={https://hexagonmath.org/2612.04693v3}
}

@misc{alphabet2026q3,
    author = "{Alphabet Inc.}",
    title = "Form {10-Q}: Quarterly report for the period ended {September} 30, 2026",
    year = "2026",
    url = "https://www.sec.gov/Archives/edgar/data/1652044/000165204426000084/goog-20260930.htm"
}

@misc{sun2026randomizedmenumechanismtwobidder,
      title={A Randomized Menu Mechanism for the Two-Bidder Two-Item Uniform Auction},
      author={Haoran Sun},
      year={2026},
      howpublished={arXiv preprint arXiv:2612.38988},
      eprint={2612.38988},
      archivePrefix={arXiv},
      primaryClass={cs.GT},
      url={https://arxiv.org/abs/2612.38988},
}

@inproceedings{ma2026learning, series={AAMAS}, title={Learning Truthful Mechanisms without Discretization}, url={http://dx.doi.org/10.65109/jtxl5273}, DOI={10.65109/jtxl5273}, booktitle={Proceedings of the 25th International Conference on Autonomous Agents and Multiagent Systems}, publisher={International Foundation for Autonomous Agents and Multiagent Systems}, author={Ma, Yunxuan and Wang, Steven (Siqiang) and Duan, Zhijian and Cheng, Yukun and Deng, Xiaotie}, collection={AAMAS}, year={2026}, pages={662--670} }

@inproceedings{cai2016duality, series={STOC ’16}, title={A duality based unified approach to Bayesian mechanism design}, url={http://dx.doi.org/10.1145/2897518.2897645}, DOI={10.1145/2897518.2897645}, booktitle={Proceedings of the forty-eighth annual ACM symposium on Theory of Computing}, publisher={ACM}, author={Cai, Yang and Devanur, Nikhil R. and Weinberg, S. Matthew}, year={2016}, month=jun, pages={926--939}, collection={STOC ’16} }

@inproceedings{cai2012algorithmic, series={STOC'12}, title={An algorithmic characterization of multi-dimensional mechanisms}, url={http://dx.doi.org/10.1145/2213977.2214021}, DOI={10.1145/2213977.2214021}, booktitle={Proceedings of the forty-fourth annual ACM symposium on Theory of computing}, publisher={ACM}, author={Cai, Yang and Daskalakis, Constantinos and Weinberg, S. Matthew}, year={2012}, month=May, pages={459--478}, collection={STOC'12} }

@article{alaei2019efficient, title={Efficient Computation of Optimal Auctions via Reduced Forms}, volume={44}, ISSN={1526-5471}, url={http://dx.doi.org/10.1287/moor.2018.0958}, DOI={10.1287/moor.2018.0958}, number={3}, journal={Mathematics of Operations Research}, publisher={Institute for Operations Research and the Management Sciences (INFORMS)}, author={Alaei, Saeed and Fu, Hu and Haghpanah, Nima and Hartline, Jason and Malekian, Azarakhsh}, year={2019}, month=Aug, pages={1058--1086} }

@inproceedings{daskalakis2012symmetries, series={EC ’12}, title={Symmetries and optimal multi-dimensional mechanism design}, url={http://dx.doi.org/10.1145/2229012.2229042}, DOI={10.1145/2229012.2229042}, booktitle={Proceedings of the 13th ACM Conference on Electronic Commerce}, publisher={ACM}, author={Daskalakis, Constantinos and Weinberg, Seth Matthew}, year={2012}, month=jun, pages={370--387}, collection={EC ’12} }

@article{border1991implementation, title={Implementation of Reduced Form Auctions: A Geometric Approach}, volume={59}, ISSN={0012-9682}, url={http://dx.doi.org/10.2307/2938181}, DOI={10.2307/2938181}, number={4}, journal={Econometrica}, publisher={JSTOR}, author={Border, Kim C.}, year={1991}, month=jul, pages={1175} }

@article{rochet1987necessary, title={A necessary and sufficient condition for rationalizability in a quasi-linear context}, volume={16}, ISSN={0304-4068}, url={http://dx.doi.org/10.1016/0304-4068(87)90007-3}, DOI={10.1016/0304-4068(87)90007-3}, number={2}, journal={Journal of Mathematical Economics}, publisher={Elsevier BV}, author={Rochet, Jean-Charles}, year={1987}, month=Jan, pages={191--200} }

@InProceedings{dutting2019optimal,
  title = 	 {Optimal Auctions through Deep Learning},
  author =       {Duetting, Paul and Feng, Zhe and Narasimhan, Harikrishna and Parkes, David and Ravindranath, Sai Srivatsa},
  booktitle = 	 {Proceedings of the 36th International Conference on Machine Learning},
  pages = 	 {1706--1715},
  year = 	 {2019},
  editor = 	 {Chaudhuri, Kamalika and Salakhutdinov, Ruslan},
  volume = 	 {97},
  series = 	 {Proceedings of Machine Learning Research},
  month = 	 {09--15 Jun},
  publisher =    {PMLR},
  url = 	 {https://proceedings.mlr.press/v97/duetting19a.html},
}

@inproceedings{duan2023scalable,
 author = {Duan, Zhijian and Sun, Haoran and Chen, Yurong and Deng, Xiaotie},
 booktitle = {Advances in Neural Information Processing Systems},
 doi = {10.52202/075280-2449},
 editor = {A. Oh and T. Naumann and A. Globerson and K. Saenko and M. Hardt and S. Levine},
 pages = {56169--56185},
 publisher = {Curran Associates, Inc.},
 title = {A Scalable Neural Network for DSIC Affine Maximizer Auction Design},
 url = {https://proceedings.neurips.cc/paper_files/paper/2023/file/af31604708f3e44b4de9fdfa6dcaa9d1-Paper-Conference.pdf},
 volume = {36},
 year = {2023}
}

@misc{copt,
  author={Dongdong Ge and Qi Huangfu and Zizhuo Wang and Jian Wu and Yinyu Ye},
  title={Cardinal {O}ptimizer {(COPT)} user guide},
  howpublished={https://guide.coap.online/copt/en-doc},
  year=2023
}

@article{massart1990tight,
  author = {Pascal Massart},
  title = {The Tight Constant in the Dvoretzky-Kiefer-Wolfowitz Inequality},
  volume = {18},
  journal = {The Annals of Probability},
  number = {3},
  publisher = {Institute of Mathematical Statistics},
  pages = {1269--1283},
  year = {1990},
  doi = {10.1214/aop/1176990746},
  url = {https://doi.org/10.1214/aop/1176990746}
}

@inproceedings{duan2026objective, title={Automated Deterministic Auction Design with Objective Decomposition}, url={http://dx.doi.org/10.1145/3774904.3792377}, DOI={10.1145/3774904.3792377}, booktitle={Proceedings of the ACM Web Conference 2026}, publisher={ACM}, author={Duan, Zhijian and Sun, Haoran and Xia, Yichong and Wang, Siqiang and Zhang, Zhilin and Yu, Chuan and Xu, Jian and Deng, Xiaotie}, year={2026}, month=Apr, pages={225--236} }

@inproceedings{ma2027learning,
title={Learning Revenue-Maximizing Auctions with {Neural Affine Maximizer}},
author={Yunxuan Ma and Wu Xin and Xiaotie Deng},
booktitle={Fifteenth International Conference on Learning Representations ({ICLR} 2027)},
year={2027},
url={https://openreview.net/forum?id=NLcwgsKnOj}
}

@misc{atashbar2026general,
  title={A General Theory of Optimal Multi-Item Auctions: Virtual Values and Dominant Strategies for Any Number of Additive or Unit-Demand Bidders with General Value Densities},
  author={Tohid Atashbar},
  howpublished={Hexagon preprint hexagon:2612.05831v6},
  year={2026},
  url={https://hexagonmath.org/2612.05831v6}
}

@misc{basford2026optimalitystraightjacketauction,
      title={The Optimality of the {Straight-Jacket Auction}},
      author={Joseph Basford and Daniele Condorelli},
      year={2026},
      howpublished={arXiv preprint arXiv:2612.34781},
      eprint={2612.34781},
      archivePrefix={arXiv},
      primaryClass={econ.TH},
      url={https://arxiv.org/abs/2612.34781},
}
